\documentclass[galaxies,article,preprints,pdftex,moreauthors]{Definitions/mdpi}

\firstpage{1}
\pubvolume{1}
\issuenum{1}
\articlenumber{0}
\pubyear{2026}
\copyrightyear{2026}
\datereceived{ }
\daterevised{ }
\dateaccepted{ }
\datepublished{ }
\AtBeginDocument{%
    \nolinenumbers
    \renewcommand{\linenumbers}{}%
  }

\newcommand{\Msun}{\,M_\odot}
\newcommand{\HI}{\ensuremath{\mathrm{H\,I}}}

\newcommand{\CII}{[C\,{\sc ii}]}
\newcommand{\OIII}{[O\,{\sc iii}]}

\newcommand{\dMS}{\delta_{\rm MS}}
\newcommand{\tdep}{t_{\rm dep}}
\newcommand{\Mmol}{M_{\rm mol}}
\DeclareRobustCommand{\rev}[1]{#1}

\Title{Testing Galaxy Gas Regulation with SKAO and the ALMA Wideband Sensitivity Upgrade: A Quantitative Case Study}

\Author{Matteo Bonato $^{1,*}$\orcidA{}, Marcella Massardi $^{1}$, Fabrizia Guglielmetti $^{2}$, Andrealuna Pizzetti $^{3,1}$ and Erlis Ruli $^{4}$}

\AuthorNames{Matteo Bonato, Marcella Massardi, Fabrizia Guglielmetti, Andrealuna Pizzetti and Erlis Ruli}

\address{%
$^{1}$ \quad INAF--Istituto di Radioastronomia and Italian ALMA Regional Centre, Via Gobetti 101, I-40129 Bologna, Italy\\
$^{2}$ \quad ESO, Karl-Schwarzschild-Straße 2, 85748 Garching bei München, Germany\\
$^{3}$ \quad ESO, Alonso de C\'{o}rdova 3107, Casilla 19, Santiago 19001, Chile\\
$^{4}$ \quad Dipartimento di Scienze Statistiche, Universit\`a degli Studi di Padova, Via Cesare Battisti 241/243, I-35121 Padova, Italy}

\corres{Correspondence: matteo.bonato@inaf.it}

\abstract{\rev{Does reduced star formation in massive galaxies reflect a depleted molecular reservoir or lower star-formation efficiency? Using a quantitative case study at $z=1.2$, we investigate how the synergy between SKAO and the ALMA Wideband Sensitivity Upgrade (WSU) can address this question. Three phenomenological relations between molecular gas mass and star-formation rate (SFR) predict CO(2--1) fluxes of 0.025--0.251 Jy km s$^{-1}$ at one tenth of an empirical reference SFR. An ideal $5\sigma$ detection of the faintest unresolved line requires about 31 h with current ALMA Band 3 sensitivity, decreasing to 16 h if the line-imaging speed doubles. The wider frequency coverage of WSU Band 2 also facilitates searches for dusty galaxies with uncertain redshifts. Our forward model accounts for sample selection, SFR uncertainties, radio scatter, active galactic nucleus (AGN) emission, CO non-detections and shared gas-conversion uncertainties. With 30 targets and a 120-h on-source ALMA budget, correct model-assignment rates range from 72\% to 91\% across the three relations and two selection strategies. Radio-assisted selection increases parent-population recovery from approximately 64\% to 83\% in the reference simulation. Combining SKAO and ALMA observations thus enables molecular-gas studies of more representative galaxy samples, improving the prospects for distinguishing gas depletion from reduced star-formation efficiency, provided that gas-conversion factors are adequately constrained. We briefly discuss related applications to jet feedback and reionization.}}

\keyword{galaxy evolution; molecular gas; star formation; quenching; radio continuum; SKA Observatory; ALMA; survey selection; Wideband Sensitivity Upgrade}

\begin{document}

\section{Introduction}\label{sec:introduction}
Star formation can decline because a galaxy receives less fresh gas, loses some of its cold reservoir through environmental processes or feedback, or converts the gas it retains into stars less efficiently. These pathways may produce similar instantaneous star-formation rates (SFRs), despite implying different molecular-gas masses and depletion times. Molecular-gas measurements can distinguish depleted from gas-rich populations, while environmental, dynamical and evolutionary information helps establish the responsible mechanisms \citep{Tacconi2020,SaintongeCatinella2022,Hardcastle2020,SchinnererLeroy2024}.

Beyond the nearby Universe, tracing gas supply, stellar growth and feedback together becomes especially challenging. \rev{Molecular-gas surveys have demonstrated strong redshift and stellar-mass trends in gas fractions and depletion times, with the most secure CO detections favouring particular subsets of the parent population} \citep{Tacconi2018,Decarli2020,Spilker2018}. Local samples reveal correlations between infrared (IR) luminosity, SFR and CO luminosity, together with significant object-to-object scatter \citep{Bonato2024Galaxies}. \rev{At higher redshift the problem is compounded by uncertainties in CO excitation, optical depth and molecular-gas conversion factors, as well as by the heterogeneous selection of dusty and optically bright systems \citep{Bolatto2013,Hodge2020,GomezGuijarro2022}.}

The observed SFR--stellar-mass relation summarises the distribution of star-forming populations at a given epoch. \rev{Individual galaxy histories can follow different trajectories.} The strongly obscured proto-spheroids modelled by Cai et al.~\citep{Cai2013} illustrate a different picture: stellar mass can accumulate through a sustained dusty star-forming phase before relatively rapid suppression of the SFR. A survey preferentially sensitive to one evolutionary phase can therefore miss other stages of the same population. On the other hand, independent radio measurements recover ensemble SFR--mass trends in appropriately selected samples \citep{Leslie2020,Bonato2021AandA}. \rev{Such results motivate joint comparisons of gas, SFR and stellar mass with explicit treatment of observational selection.}

Deep, wide-area radio surveys from the Square Kilometre Array Observatory (SKAO) and its precursors can provide independent estimates of obscured star formation, identify radio-loud active galactic nuclei (AGN) and characterise the environments of large galaxy populations \citep{Prandoni2024,Delhaize2017,Delvecchio2021}. The LOw Frequency ARray (LOFAR) deep fields demonstrate the sensitivity of low-frequency radio surveys to star-forming galaxies and the importance of calibrating radio-derived SFRs \citep{Bonato2021AandA}, while radio-source counts demonstrate the importance of disentangling star formation from nuclear emission \citep{Bonato2021MNRAS}. On the millimetre side, the Atacama Large Millimeter/submillimeter Array (ALMA) has mapped molecular gas and dust with sufficient sensitivity to probe the relation between the star-forming population and its cold reservoir. Recent ALMA Band 3 source counts describe the contributions of dusty galaxies and radio-selected AGN near 100 GHz \citep{Bonato2025ApJ}. High-resolution ALMA observations of nearby radio-quiet AGN also reveal compact nuclear continuum emission around 100 GHz \citep{Ricci2023}, which should be distinguished from host-galaxy emission when interpreting millimetre measurements. A joint analysis must account for the different selection functions of the radio and millimetre samples.

Our $z=1.2$ case study asks how radio-selected population information and CO measurements can distinguish the gas--SFR behaviours expected under different forms of gas regulation. At fixed redshift and stellar mass, we determine how well joint SKAO and ALMA measurements could separate contrasting molecular-gas behaviours, using public CO samples and current sensitivity calculations as empirical anchors. We then evaluate what changes with the staged ALMA Wideband Sensitivity Upgrade (WSU): improved reference line-imaging speed, substantially broader spectral grasp, and more efficient access to the additional diagnostics needed to control gas-mass estimates \citep{Carpenter2022,ALMAWSUoverview2026,ALMAWSUstatus2026}. This connects the planned upgrade to the measurements needed for a population-level gas test. \rev{The remainder of the paper is organised as follows. Section~\ref{sec:instruments} summarises the facility capabilities, and Section~\ref{sec:science} introduces the gas-regulation scenarios. Sections~\ref{sec:forecast} and \ref{sec:results} present the case study and its observing requirements. Section~\ref{sec:completeness} examines sample selection and public survey data, and Section~\ref{sec:forward} tests model discrimination with simulated catalogues. Sections~\ref{sec:othercases} and \ref{sec:roadmap} discuss related applications and observational priorities; Section~\ref{sec:conclusions} summarises our findings.}

\section{Facility capabilities and complementary observables}\label{sec:instruments}
\subsection{WSU capabilities and their implementation}
The WSU upgrades the receiver and signal chains, correlators and data-processing systems. Following the 2025 System Preliminary Design Review, the observatory describes a staged roll-out with an initial twofold system-bandwidth release expected in the early 2030s. The longer-term goal is a fourfold bandwidth increase \citep{ALMAWSUstatus2026,Carpenter2022}. The initial release is planned to use Band 2 as its first wideband receiver and at least 36 upgraded antennas; the expected point-source sensitivity of that subset is comparable to the present 43-antenna array, owing to digital-efficiency improvements \citep{ALMAWSUstatus2026}. The WSU science overview quotes reference improvements in imaging speed for specified configurations, including line surveys and continuum imaging \citep{ALMAWSUoverview2026}. \rev{We examine a conditional factor-of-two line-imaging-speed gain for the CO(2--1) experiment.} Band 2 (67--116 GHz) is also offered in Cycle 13, before delivery of the WSU correlator bandwidth \citep{ALMAProposersGuide2026}.

\rev{The ALMA WSU documentation describes a progression from $4$ to $8$ and ultimately $16$ GHz of processed bandwidth per sideband and polarisation \citep{ALMAWSUtech2025}. The usable frequency coverage of a redshift scan depends on the receiver, sideband placement and atmospheric transmission. For a fixed spectral resolution, the noise per line channel depends on receiver and correlator performance; imaging-speed gains are consequently configuration dependent \citep{Carpenter2022}.} We therefore use the current ALMA 12-m Array to establish the Band 3 sensitivity reference and consider the published WSU imaging-speed gain separately.

The current funded SKAO construction scope comprises 80 new SKA-Mid dishes together with 64 MeerKAT dishes, and 257 SKA-Low stations; the full design baseline corresponds to 133 new Mid dishes plus MeerKAT and 512 Low stations \citep{SKAOspec2026}. SKA-Mid Bands 1 and 2 cover 350--1050 and 950--1760 MHz, while SKA-Low spans 50--350 MHz. \rev{The corresponding radio survey sensitivity depends on array completion, weighting, calibration and source size} \citep{SKAOcalc2026,Braun2019}.

\begin{table}[H]
\centering\small
\caption{\rev{Observing regimes with indicative redshift ranges. Direct measurements refer to individual line detections.}}\label{tab:regimes}
\begin{tabularx}{\linewidth}{>{\raggedright\arraybackslash}p{.16\linewidth}>{\raggedright\arraybackslash}p{.24\linewidth}>{\raggedright\arraybackslash}p{.27\linewidth}X}
\toprule
Regime & SKAO measurement & Complementary ALMA measurement & Main limitation \\\midrule
Nearby ($z\lesssim0.4$, illustrative) & Direct/stacked \HI\ masses, continuum SFR/AGN and environment & CO, dust, gas kinematics and resolved molecular-to-atomic transition & \rev{\HI{} surface brightness} and mass sensitivity; matched beams \\
Intermediate ($0.5\lesssim z\lesssim3$) & Radio-continuum detections or upper limits; AGN structure; statistical \HI\ stacking in suitable samples & CO/[C\,{\sc i}]/dust targeted gas measurements and selected redshift scans & \rev{Radio--SFR calibration, selection, CO opacity and conversion factors} \\
Reionization ($z\gtrsim6$) & Statistical SKA-Low 21-cm signal from the IGM & \CII, \OIII, dust and redshifts for a targeted galaxy subsample & Field overlap, sample size, foregrounds and redshift windows \\\bottomrule
\end{tabularx}
\end{table}

\begin{table}[H]
\centering\small
\caption{\rev{Instrumental inputs for the $z=1.2$ case study. The continuum depth is an illustrative input; WSU specifications describe the planned staged deployment.}}\label{tab:instrument_comparison}
\begin{tabularx}{\linewidth}{>{\raggedright\arraybackslash}p{.23\linewidth}>{\raggedright\arraybackslash}p{.35\linewidth}X}
\toprule
\textbf{Facility/stage} & \textbf{Documented reference} & \textbf{Use in this study} \\\midrule
ALMA Cycle 13, Band 3 & 43 $\times$ 12-m antennas; ASC rms $0.22977$ mJy per 50 km s$^{-1}$ in 1 h at 104.79 GHz & Present CO(2--1) thermal-noise baseline \\
ALMA Cycle 13, Band 2 & 67--116 GHz; similar sensitivity to Band 3 in their 84--116 GHz overlap & \rev{Alternative current receiver with similar sensitivity in the overlap region} \\
Initial ALMA WSU, Band 2 & At least 36 upgraded antennas; $2\times$ system bandwidth; anticipated current-array-like point-source sensitivity & Wider line scans; separate, conditional $2\times$ imaging-speed illustration \\
SKA-Mid, Band 2 & 950--1760 MHz; 80 new dishes plus 64 MeerKAT dishes in the funded construction phase & Radio SFR/AGN constraints; illustrative $2\,\mu$Jy beam$^{-1}$ at 1 h \\\bottomrule
\end{tabularx}
\end{table}

\subsection{Frequency coverage, line sensitivity and extended emission}
The frequency coverage of SKA-Mid nominally includes redshifted 21-cm emission up to $z\simeq3.06$. In practice, the reach of individual-galaxy \HI\ measurements is limited by line and surface-brightness sensitivity. The MeerKAT International GHz Tiered Extragalactic Exploration (MIGHTEE) survey detected 11 individual \HI{}-emitting galaxies at $z>0.25$, reaching $z=0.3841$; stacking with the Giant Metrewave Radio Telescope (GMRT) has recovered a population-averaged \HI\ signal around $z\simeq1.3$ \citep{Jarvis2025,Chowdhury2021}. The first technique measures the gas in individual galaxies, whereas the second constrains an ensemble average. \HI\ absorption against bright background radio sources probes gas along individual sightlines \citep{MorgantiOosterloo2018}.

\rev{For unresolved, optically thin \HI\ emission, the atomic-gas mass is given by \citet{Meyer2017} as}
\begin{equation}
 \frac{M_{\mathrm{HI}}}{M_\odot}= \frac{2.356\times10^{5}}{1+z}\left(\frac{D_L}{{\rm Mpc}}\right)^2\left(\frac{S_{\mathrm{HI}}\Delta v}{{\rm Jy\,km\,s^{-1}}}\right)\text{\rev{,}}
\label{eq:hi}
\end{equation}
\rev{where $D_L$ is the luminosity distance and $S_{\rm HI}\Delta v$ is the 21-cm flux integrated using the rest-frame velocity convention.} Converting this relation into a mass limit requires a line width and channel sensitivity; spatially extended emission further depends on weighting and short spacings. \rev{Joint SKAO--ALMA measurements require comparable physical scales and sensitivity to the emitting gas. At high redshift, stacking can recover population-average atomic-gas signals near $z\sim1$ even when individual galaxies are below the detection limit \citep{Chowdhury2020,Chowdhury2021}.} \rev{For an unresolved line with a rectangular profile of width $W$, measured in independent channels of width $\delta v$ and rms noise $\sigma_{\rm ch}$, the idealised integrated-flux threshold at signal-to-noise ratio $n$ is $n\sigma_{\rm ch}\sqrt{W\delta v}$.} The covariance-aware expression for an arbitrary line profile is given in Appendix~\ref{app:noise}.

\section{Gas regulation and the observed star-forming sequence}\label{sec:science}
\subsection{Population relations and evolutionary histories}
A correlation between SFR and stellar mass is observed in many star-forming samples, and the star-forming main sequence (MS) provides a convenient way to describe it. Its measured slope and scatter nevertheless depend on how galaxies are selected and how their SFRs and masses are inferred. \rev{The ensemble relation describes a population at one epoch, whereas individual histories can follow different tracks.} The distinction is particularly important when rest-optical surveys are compared with far-infrared and radio observations, which can include strongly obscured systems poorly represented in optical samples \citep{Cai2013,Hodge2020,Speagle2014}.

Cai et al. \citep{Cai2013} provide a concrete illustration for dusty proto-spheroids. Their Fig.~18 and Appendix describe the co-evolution of gas, stellar mass, SFR and obscuration. In massive haloes, an initially dust-enshrouded phase sustains vigorous star formation while the stellar mass grows; strong feedback then brings the activity to a relatively abrupt end. Lower-mass systems follow more extended histories. \rev{An optically selected sample can therefore favour stages that become visible after substantial stellar growth. Spectral-synthesis codes such as STARLIGHT recover contributions from stellar populations of different ages and metallicities and estimate attenuation in galaxies with measurable optical spectra \citep{CidFernandes2005}. Such analyses help reconstruct the earlier star-formation history of detected galaxies; recovering sources absent from the optical sample requires complementary infrared or radio selection.} These tracks offer a physically motivated alternative to treating a cross-sectional MS as an evolutionary law. \rev{The applicability of these model tracks depends on the galaxy population. Cai et al.~\citep{Cai2013} treat much of the IR population at $z<1.5$ with a different prescription; our $z=1.2$ calculation uses an independent phenomenological benchmark.}

Radio observations provide a useful counterpoint. Leslie et al. \citep{Leslie2020} used stacking at 3 GHz to examine an ensemble relation for approximately 200,000 mass-selected galaxies out to $z\sim5$. \rev{The GOODS--ALMA study} by G\'omez-Guijarro et al. \citep{GomezGuijarro2022} finds compact systems with short depletion times inside the scatter of the observed MS. Xiao et al. \citep{Xiao2023} further demonstrate the consequences of missing optically faint, dusty galaxies. \rev{Gas measurements and evolutionary information are therefore needed to interpret the statistical SFR--mass trend.}

For the present problem we therefore consider CO luminosity, SFR, stellar mass, redshift, extinction, size and environment jointly, with their observational selection made explicit. \rev{We use MS-normalised quantities as empirical coordinates for comparison with published molecular-gas studies.}

\subsection{A constant-SFR example}
As a simple benchmark, consider a dusty star-forming phase with constant SFR $\psi$ lasting $\Delta t$, during which stars accumulate as $M_\star(t)=M_{\star,\mathrm{start}}+(1-R)\psi(t-t_{\mathrm{start}})$ with return fraction $R$. Setting $R=0.4$, $M_{\star,\mathrm{start}}=10^9\Msun$ and $\psi=100\Msun\,{\rm yr}^{-1}$ gives $M_\star\simeq2.5\times10^{10}\Msun$ after 0.4 Gyr and $4.3\times10^{10}\Msun$ after 0.7 Gyr, while the SFR is unchanged. This calculation illustrates how stellar mass can grow during a nearly constant-SFR phase; the detailed trajectories in Cai et al.~\citep{Cai2013} follow a more complete physical model. The observed location of this population depends on its optical detectability and on what redshift- and mass-dependent comparison relation has been fitted. A population-wide SFR--mass correlation therefore does not uniquely establish how one individual galaxy evolves.

\rev{The SFR--mass distribution of the population also depends on the halo mass dependence of the individual histories.} More massive haloes may sustain different inflow rates or feedback histories. To confront such models with observations, one would have to apply the same optical, far-infrared and radio selection functions to synthetic and observed catalogues.

\subsection{Observed scaling relations and competing explanations}
The extended GALEX Arecibo SDSS Survey (xGASS) and its CO counterpart (xCOLD GASS) established the strong relationship between cold-gas content and star-formation activity across mass-selected local populations \citep{Catinella2018,Saintonge2017}. The atomic-to-molecular balance depends on shielding, metallicity and local radiation conditions \citep{Krumholz2009}, while cloud-scale observations demonstrate that gas surface density and small-scale dynamical state are not interchangeable with a galaxy-integrated star-formation efficiency \citep{SchinnererLeroy2024}. At higher redshift, the Plateau de Bure High-z Blue Sequence Survey (PHIBSS) and its extensions find evolving molecular-gas fractions and depletion times with redshift, mass and offset from the MS \citep{Tacconi2018,Tacconi2020}. A short depletion time may reflect efficient gas consumption, while a high gas fraction can coexist with feedback; neither diagnostic alone determines the inflow or outflow history. Satellite stripping, morphological stabilisation, inefficient cloud collapse and changes in CO excitation can lead to overlapping combinations of gas fraction, CO luminosity and SFR \citep{Cortese2021,SaintongeCatinella2022}. In particular, the detailed environmental review in \citep{Cortese2021} cautions that ram-pressure removal of some cold gas need not produce prompt or complete quenching. This underlines why a gas-fraction measurement must be interpreted alongside orbital/environmental information and the time history of the SFR.

For comparison with the literature, we define the offset from the star-forming main sequence as $\dMS=\mathrm{SFR}/\mathrm{SFR}_{\rm MS}(M_\star,z)$ and the molecular-gas depletion time as $\tdep=\Mmol/\mathrm{SFR}$, where $\Mmol$ is the molecular-gas mass. The reference $\mathrm{SFR}_{\rm MS}$ is taken from an empirical SFR--mass relation whose calibration depends on sample selection. At fixed $M_\star$ and $z$, we compare three idealised gas--SFR dependencies:
\begin{equation}
 \tdep(z,\dMS)=t_0(1+z)^{B}\dMS^{C},\qquad
 \Mmol=\mathrm{SFR}_{\rm MS}\,t_0(1+z)^B\dMS^{1+C}\text{\rev{,}}
 \label{eq:scalings}
\end{equation}
\rev{where $t_0$ sets the depletion-time normalisation, $B$ describes its redshift dependence and $C$ its dependence on $\dMS$.} For $C=0$, molecular-gas mass scales directly with SFR (a supply-limited description); for $C=-1$, molecular-gas mass remains nearly constant as SFR declines (an efficiency-limited description); $C=-0.44$ approximates the empirical PHIBSS depletion-time slope \citep{Tacconi2018}. \rev{These relations bracket possible population behaviours, which may arise through several mechanisms:} gas loss may reflect starvation, winds or environmental processes, whereas inefficient star formation may arise from turbulence, heating or dynamical conditions. Observations of passive galaxies at intermediate redshift also reveal departures from star-forming scaling relations: CO observations from the Large Early Galaxy Astrophysics Census (LEGA-C) analysed by Spilker et al.~\citep{Spilker2018}, for instance, probe a distinctly selected population. A difference in the gas--SFR slope must ultimately be interpreted together with stellar ages, environment and gas kinematics.

The comparison is sensitive to the conditional distribution $p(L'_{\rm CO},\mathrm{SFR},M_\star,z)$, where $L'_{\rm CO}$ denotes the CO line luminosity in brightness-temperature units. At fixed conversion and excitation factors, the molecular-mass slope with respect to $\log\dMS$ is $1+C$. Stellar ages, metallicities, environment and gas kinematics provide additional constraints on the physical origin of that slope.

\subsection{Radio samples and their selection effects}
SKA-Mid provides sensitive continuum surveys and information on radio AGN, potentially allowing large parent catalogues and matched targeted ALMA follow-up. Nevertheless, the rest-frame 1.4-GHz luminosity--SFR conversion depends on the far-infrared/radio correlation, which has measured dependences on redshift, stellar mass and sample selection \citep{Delhaize2017,Delvecchio2021}. Continuum flux can also be boosted by AGN precisely in the populations where quenching is most interesting \citep{Hardcastle2020,Harrison2024}. \rev{We therefore model the radio continuum as a noisy SFR diagnostic with an AGN contribution. At higher rest-frame frequencies, around 33 GHz, thermal free--free emission often dominates in star-forming regions, providing a more direct, extinction-insensitive tracer of recent star formation through the ionising output of young massive stars \citep{Murphy2011,Humire2025}. The thermal fraction depends on frequency and source properties; at the rest-frame frequency of 3.08 GHz sampled by our observed 1.4-GHz measurements at $z=1.2$, synchrotron emission remains important.}

We would therefore define the parent population using well-characterised near-infrared and other multi-wavelength data, including probability distributions for redshift and SFR. Deep radio measurements---detections and upper limits alike---would then provide information on obscured star formation and AGN activity. ALMA follow-up could be allocated across bins of $M_\star$, redshift and SFR, with environment and AGN incidence recorded. Selecting targets solely above a radio-flux threshold would discard many low-SFR objects and risk biasing the inferred gas relation.

\section{A worked CO experiment at $z=1.2$}\label{sec:forecast}
\subsection{Scope and numerical choices}
We take a representative intermediate-redshift, massive galaxy as a common reference for comparing alternative molecular-gas behaviours. We adopt flat $\Lambda$CDM with $H_0=67.66$ km s$^{-1}$ Mpc$^{-1}$ and $\Omega_m=0.3111$ \citep{Planck2018_cosmology}, $z=1.2$ and $\log_{10}(M_\star/\Msun)=10.7$. \rev{We calculate the MS SFR using the parametrisation of \citet{Speagle2014}:}
\begin{equation}
\log_{10}{\mathrm{SFR}_{\rm MS}\over \Msun\,{\rm yr}^{-1}}=
[0.84-0.026t(z)]\log_{10}\left(\frac{M_\star}{M_\odot}\right)-[6.51-0.11t(z)],
\label{eq:ms}
\end{equation}
where $t(z)$ is cosmic age in Gyr. This empirical relation supplies the comparison SFR at a given mass and redshift. \rev{Applying it to radio- or far-IR-selected galaxies requires consistent stellar-mass and initial mass function (IMF) conventions.} \rev{For Eq.~(\ref{eq:scalings}) we adopt $B=-0.57$ following \citet{Tacconi2018} and an illustrative normalisation $t_0=1.10$ Gyr.} The resulting MS SFR is $41.3\Msun$ yr$^{-1}$ and the MS molecular depletion time is $0.70$ Gyr.

The observed CO(2--1) frequency is $104.790$ GHz ($z=1.2$), within the overlapping nominal receiver ranges of ALMA Band 2 and Band 3. \rev{The Cycle 13 Proposer's Guide\footnote{\url{https://almascience.eso.org/proposing/proposers-guide}} specifies that the Observing Tool selects Band 3 when a spectral setup is feasible in both bands \citep{ALMAProposersGuide2026}.} We assume $r_{21}\equiv L'_{21}/L'_{10}=0.76$, $\alpha_{\rm CO}=4.36\,\Msun({\rm K\,km\,s^{-1}\,pc^2})^{-1}$ including helium, and a 300 km s$^{-1}$ line width. \rev{The conversion factor is a commonly adopted reference for molecular gas in the Milky Way and nearby star-forming galaxies} \citep{Bolatto2013}. The ALMA Spectroscopic Survey in the Hubble Ultra Deep Field (ASPECS) finds a mean $r_{21}=0.75\pm0.11$ at $z<2$ \citep{Boogaard2020}, close to our fiducial choice, although excitation in the low-SFR population may differ. Its uncertainty corresponds to roughly 0.06 dex in inferred line luminosity or molecular mass at fixed other inputs, before allowing for galaxy-to-galaxy excitation variations. \rev{Both $r_{21}$ and $\alpha_{\rm CO}$ may vary with galaxy properties. Low-$J$ CO lines are generally optically thick: their brightness saturates with increasing optical depth at fixed excitation temperature and depends on the velocity field and emitting area. This is especially relevant to compact, high-column-density systems and introduces uncertainty into the relation between CO luminosity and molecular mass. These opacity effects enter the excitation and conversion factors adopted here; measurements of less opaque isotopologues and multiple transitions can help constrain them \citep{Bolatto2013,Carilli2013}.} The observed CO luminosity and inferred molecular mass are related by
\begin{align}
L'_{21}&=3.25\times10^7(S_{21}\Delta v)D_L^2\nu_{\rm obs}^{-2}(1+z)^{-3},\label{eq:co}\\
\Mmol&=\frac{\alpha_{\rm CO}}{r_{21}}L'_{21},\label{eq:mol}
\end{align}
where $L'_{21}$ is the CO(2--1) luminosity in K km s$^{-1}$ pc$^2$, $S_{21}\Delta v$ is the velocity-integrated CO(2--1) flux in Jy km s$^{-1}$, $D_L$ is luminosity distance in Mpc, and $\nu_{\rm obs}$ is observed frequency in GHz \citep{Solomon2005,Carilli2013}.

\begin{table}[H]
\centering\small
\caption{\rev{Inputs of the worked experiment. Published relations and instrument references are distinguished from assumed scenario parameters.}}\label{tab:inputs}
\begin{tabularx}{\linewidth}{>{\raggedright\arraybackslash}p{.32\linewidth}>{\raggedright\arraybackslash}p{.25\linewidth}X}
\toprule Input & Adopted value & Status/interpretation\\\midrule
Redshift, stellar mass & $1.2$, $\log M_\star=10.7$ & Scenario; narrow-bin example\\
MS SFR functional form & \rev{$\mathrm{SFR}_{\rm MS}(M_\star,z)$, Eq.~(\ref{eq:ms})} & \rev{$41.3\Msun$ yr$^{-1}$ at the reference mass and redshift; consistent IMF conventions required}\\
Depletion slope in $z$ & $B=-0.57$ & Documented approximate PHIBSS fit\\
Depletion slope in $\dMS$ & $C=0,-0.44,-1$ & Two boundary scenarios and empirical PHIBSS slope\\
MS $\tdep$ normalisation & $t_0=1.10$ Gyr & Scenario, $\tdep(z=1.2,\dMS=1)\simeq0.70$ Gyr\\
CO excitation, conversion & $r_{21}=0.76$, $\alpha_{\rm CO}=4.36$ & Fiducial; ASPECS mean $r_{21}=0.75\pm0.11$; conversion scenario\\
Line width, channel width & $W=300$, $\delta v=50$ km s$^{-1}$ & Scenarios\\
Current ALMA Band 3 ASC benchmark & $\sigma_{\rm ch}\simeq0.2298$ mJy (Dec $-27^\circ46^\prime$); $0.23506$ mJy (Dec $0^\circ$), 1 h, 50 km s$^{-1}$ & \rev{Current-array point-source noise; $T_{\rm sys}\simeq76.8$ K}\\
Radio rms reference & $2.0\,\mu$Jy beam$^{-1}$ (1 h) & \rev{Illustrative continuum sensitivity}\\
Intrinsic scatter / slope-calibration uncertainty & $0.25$ dex / $0$--$0.30$ dex per dex & Scenarios for experiment sensitivity\\\bottomrule
\end{tabularx}
\end{table}

\subsection{A current Band 3 sensitivity reference}\label{sec:asc}
For CO(2--1) at $z=1.2$ ($104.790$ GHz), the public ALMA Sensitivity Calculator\footnote{\url{https://almascience.hq.eso.org/proposing/sensitivity-calculator}} gives an rms of $0.22977$ mJy per 50 km s$^{-1}$ channel in one hour for 43 antennas and dual polarization at declination $-27^\circ46'$. The corresponding value at declination $0^\circ$ is $0.23506$ mJy. The calculator used automatic weather selection ($T_{\rm sys}=76.83$ K, PWV $=5.186$ mm). We adopt the first result throughout. \rev{The calculation uses the 12-m Array in the unresolved-source limit, with the angular-resolution input set to zero. This returns the point-source flux-density sensitivity independently of a specified beam. A particular C-configuration and imaging weighting would be selected once the angular size and required spatial resolution of the targets were known.}

For a rectangular line profile with full velocity width $W=300$ km s$^{-1}$, sampled in statistically independent channels of width $\delta v=50$ km s$^{-1}$, the integrated-flux threshold is
\begin{equation}
 (S_{21}\Delta v)_{n\sigma}(t)=n\,\sigma_{\rm ch,1h}\sqrt{W\,\delta v}\left(\frac{t}{1\,\mathrm{h}}\right)^{-1/2}.
 \label{eq:lim}
\end{equation}

\rev{Here $t$ is on-source integration time and $\sigma_{\rm ch,1h}$ is the rms flux density per channel in one hour. We adopt an integrated line S/N of 5 as a conventional benchmark for individual measurements of the reference galaxies at $z=1.2$, giving approximately $0.141$ Jy km s$^{-1}$ in one hour. A $3\sigma$ measurement requires 0.36 times the integration time at the same flux and line width, with a fractional flux uncertainty of approximately 33\%, compared with 20\% at $5\sigma$. Searches over uncertain line centres require accounting for multiple trials (Appendix~\ref{app:noise}). The same line width and unresolved-source assumption are used throughout Section~\ref{sec:results}; Section~\ref{sec:endtoend} uses all measured fluxes, irrespective of S/N.} For resolved emission, the sensitivity also depends on array configuration and surface-brightness recovery. The thermal-noise normalisation is for current Band 3 and serves as a baseline against which the published WSU speed-gain scenarios can be evaluated \citep{ALMATechHandbook2026,ALMAWSUoverview2026}.

\subsection{Radio-continuum selection benchmark}
For the radio selection illustration, we adopt $\mathrm{SFR}=1.49\times10^{-10}L_{\rm TIR}/L_\odot$, where $L_{\rm TIR}$ is total infrared luminosity. This calibration depends on the assumed IMF and star-formation history \citep{Kennicutt2012}. We use two published relations for the total-infrared-to-radio luminosity ratio $q_{\rm TIR}$:
\begin{align}
 q_{\rm TIR}(z)&=2.88(1+z)^{-0.19},\label{eq:q1}\\
 q_{\rm TIR}(M_\star,z)&=2.646(1+z)^{-0.023}-0.148[\log_{10}(M_\star/M_\odot)-10].\label{eq:q2}
\end{align}
The first relation is from Delhaize et al.~\citep{Delhaize2017} and the second from Delvecchio et al.~\citep{Delvecchio2021}. Here $q_{\rm TIR}\equiv\log_{10}[(L_{\rm TIR}/3.75\times10^{12}\,\mathrm{Hz})/L_{1.4}]$, with $L_{\rm TIR}$ in W and $L_{1.4}$ the rest-frame 1.4-GHz luminosity in W Hz$^{-1}$. Assuming a radio spectral index $\alpha=-0.7$, defined by $L_\nu\propto\nu^\alpha$, the predicted observed 1.4-GHz flux density is
\begin{equation}
 S_{1.4}=\frac{L_{1.4}(1+z)^{1+\alpha}}{4\pi D_L^2}.
 \label{eq:radio}
\end{equation}

At $z=1.2$, this yields $13.7\,\mu$Jy at $\dMS=1$ and $1.37\,\mu$Jy at $\dMS=0.1$ with Eq.~(\ref{eq:q1}); Eq.~(\ref{eq:q2}) gives $13.3$ and $1.33\,\mu$Jy, respectively, for the selected mass. The two calibrations give similar fluxes at this mass and redshift, although their differences can be larger for other galaxy populations. With an illustrative $2\,\mu$Jy beam$^{-1}$ rms in one hour, a $1.37\,\mu$Jy source requires about $53$ h to reach $5\sigma$ in ideal thermal scaling; it would be missed by many shallower radio catalogues. Intrinsic radio--SFR scatter, AGN emission, flux errors and confusion broaden the resulting selection function.

\section{Model predictions and observing requirements}\label{sec:results}
\subsection{Contrasting molecular reservoirs at fixed offset}
\begin{figure}[H]\centering
\includegraphics[width=.99\linewidth]{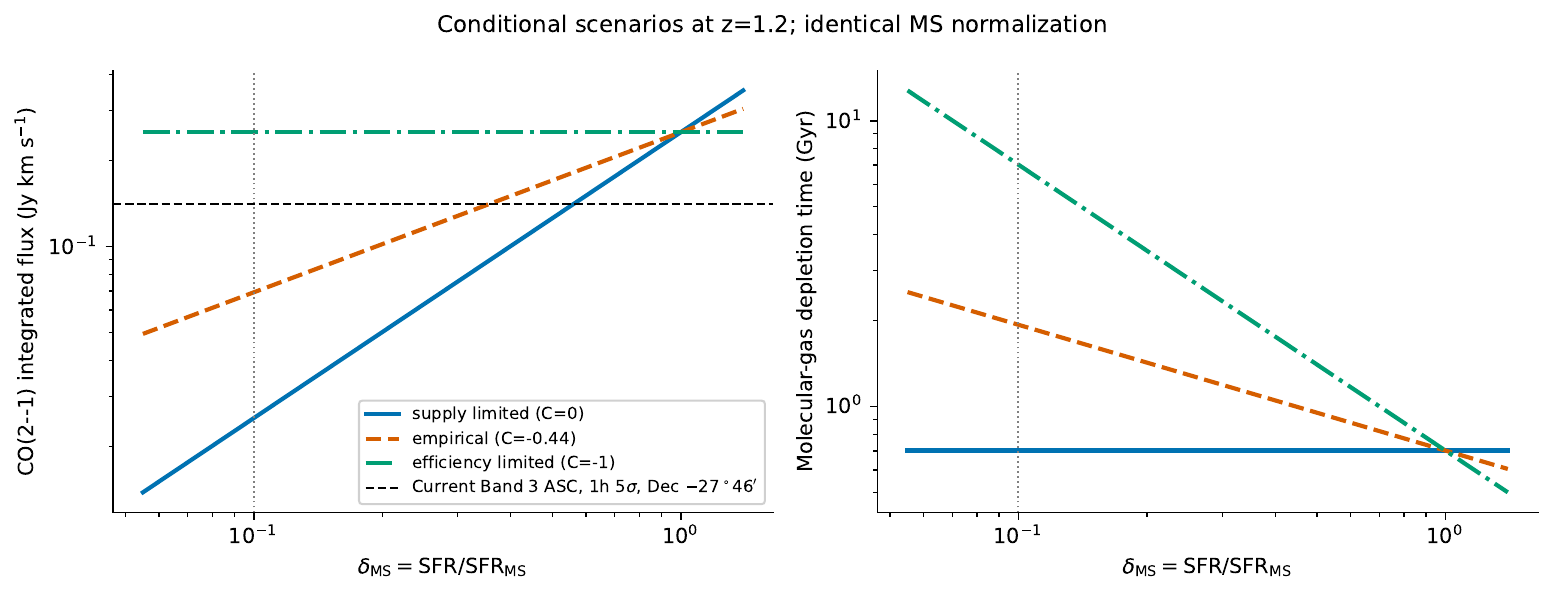}
\caption{\rev{An illustrative comparison of three gas--SFR relations} at $z=1.2$ and $\log M_\star=10.7$. Left: CO(2--1) line flux as a function of offset from the MS for three prescriptions; the horizontal dashed line is the \emph{derived} one-hour, 5$\sigma$ integrated limit anchored to the public ASC at Dec $-27^\circ46^\prime$. Right: molecular depletion time. \rev{The curves show the predicted gas contents and depletion times; ancillary observations constrain their physical origins.}}\label{fig:gas}
\end{figure}

Table~\ref{tab:results} and Figure~\ref{fig:gas} show three \emph{conditional predictions}. They share a reference molecular-gas mass of $\Mmol\simeq2.9\times10^{10}\Msun$. At $\dMS=0.1$, $C=0$ predicts $\Mmol\simeq2.9\times10^9\Msun$, $C=-0.44$ predicts $\Mmol\simeq8.0\times10^9\Msun$, and $C=-1$ retains the reference molecular-gas mass. The corresponding CO fluxes are approximately $0.025$, $0.069$ and $0.251$ Jy km s$^{-1}$. The order-of-magnitude range in line flux gives a useful observational lever arm for separating gas-poor from gas-retaining populations. Identifying the underlying quenching mechanism additionally requires complementary physical information.

\begin{table}[H]
\centering\small
\caption{\rev{Worked values for fixed $M_\star$ and $z=1.2$. CO fluxes derive from Eqs.~(\ref{eq:scalings})--(\ref{eq:mol}). Ideal on-source times for an integrated $5\sigma$ line use the current Band 3 point-source noise of $0.229768$ mJy per 50 km s$^{-1}$ in one hour (Dec $-27^\circ46^\prime$).}}\label{tab:results}
\begin{tabular}{rrrrrrr}
\toprule
$\dMS$ & SFR & $F_{\rm CO}$, $C=0$ & $F_{\rm CO}$, $C=-0.44$ & $F_{\rm CO}$, $C=-1$ & $t_5(C=0)$ & $t_5(C=-0.44)$\\
 & ($\Msun$/yr) & \multicolumn{3}{c}{(Jy km s$^{-1}$)} & \multicolumn{2}{c}{(h)}\\ \midrule
1.0 & 41.3 & 0.251 & 0.251 & 0.251 & 0.31 & 0.31\\
0.3 & 12.4 & 0.075 & 0.128 & 0.251 & 3.48 & 1.21\\
0.1 & 4.13 & 0.025 & 0.069 & 0.251 & 31.3 & 4.13\\\bottomrule
\end{tabular}
\end{table}

\subsection{Sample size and model discrimination}
\rev{A population test compares the slopes $\beta=1+C$ of the conditional gas--SFR relation in Eq.~(\ref{eq:scalings}). For three equally populated bins at $\dMS=0.1$, $0.3$ and $1$, let $x_i=\log_{10}\delta_{{\rm MS},i}$ and $V_x=N_{\rm tot}^{-1}\sum_i(x_i-\bar x)^2\simeq0.1668$ dex$^2$. Here $N_{\rm tot}=30$ represents ten galaxies per bin. Let $\sigma_y$ be the independent scatter in log CO-derived gas mass and $\sigma_g$ the standard deviation of a shared differential slope-calibration error. For a fit with a free intercept, the slope uncertainty is}
\begin{equation}
 \sigma_\beta^2\simeq\frac{\sigma_y^2}{N_{\rm tot}V_x}+\sigma_g^2.
 \label{eq:sampleprecision}
\end{equation}

\begin{figure}[H]\centering
\includegraphics[width=.99\linewidth]{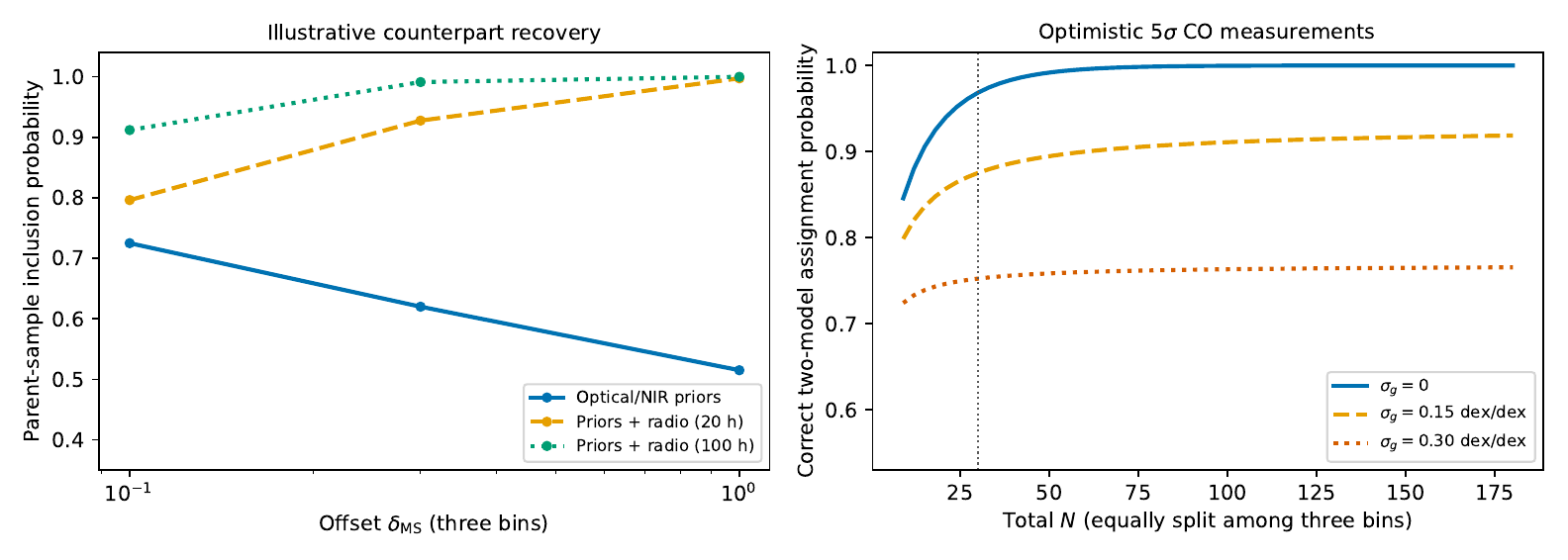}
\caption{\rev{Illustrative selection and statistical-precision estimates. Left: parent-sample inclusion probability for optical/NIR priors alone and after recovery with 20- or 100-h radio measurements under the assumed dust and radio-selection model. Right: two-model assignment probability from Eq.~(\ref{eq:sampleprecision}) for a total of $N$ galaxies split equally among three SFR-offset bins, assuming $5\sigma$ CO measurements, $\sigma_y\simeq0.265$ dex and the indicated shared slope-calibration dispersion $\sigma_g$ (dex per dex).}}\label{fig:significance}
\end{figure}

\rev{This Gaussian estimate assumes known bin positions and independent random scatter. For an intrinsic dispersion of $\sigma_{\rm int}=0.25$ dex and CO measurements at $5\sigma$, the first-order log-flux error is $1/(5\ln10)\simeq0.087$ dex. Thus $\sigma_y^2=0.25^2+(5\ln10)^{-2}\simeq0.0700$ dex$^2$. With $\sigma_g=0.15$ dex per dex, Eq.~(\ref{eq:sampleprecision}) gives $\sigma_\beta\simeq\sqrt{0.0700/(30\times0.1668)+0.15^2}\simeq0.191$ for 30 galaxies and $0.172$ for 60. For the $C=0$ and $C=-0.44$ relations ($\Delta\beta=0.44$), an equal-prior midpoint assignment gives the correct-assignment probability $\Phi[\Delta\beta/(2\sigma_\beta)]$, where $\Phi$ is the standard normal cumulative distribution. The resulting probabilities are approximately $0.875$ and $0.900$, respectively. A seeded Gaussian Monte Carlo reproduces the 30-object result within sampling noise. The right panel of Figure~\ref{fig:significance} presents this two-model calculation; Section~\ref{sec:endtoend} describes a separate three-model experiment with noisy fluxes and uncertain SFRs.}

\rev{The 30-object allocation serves as an illustrative sample size. Table~\ref{tab:budget} compares the cost of the three-bin experiment with the single-bin cases.} Lower-S/N measurements, non-detections and unequal exposure times require a flux-space, selection-aware analysis. \rev{The parameter $\sigma_g$ describes differential variations in $\alpha_{\rm CO}/r_{21}$ with SFR; a uniform multiplicative conversion error shifts the intercept.}

\subsection{Integration times for single-bin and three-bin samples}
\rev{Table~\ref{tab:budget} summarises the integration times for the reference $z=1.2$ galaxies under the two fainter gas prescriptions. Obtaining individual $5\sigma$ detections for the gas-poor population at $\dMS=0.1$ is particularly costly. At $\dMS=0.3$, the observations are considerably shorter, although the mass prescriptions are less separated. At declination $0^\circ$, the on-source times increase by approximately $4.7\%$. For illustration, we also report execution budgets assuming overheads equal to 50\% of on-source time. Actual overheads depend on the target positions, scheduling blocks, configuration and calibrations and are calculated by the ALMA Observing Tool \citep{ALMAProposersGuide2026}.}

A fixed observing budget can be distributed across SFR bins, with deeper multi-line observations reserved for calibration and all measured CO fluxes retained in the likelihood. \rev{This strategy retains statistical information from the entire targeted sample, including low-S/N flux measurements.}

\begin{table}[H]\centering\small
\caption{\rev{Current-ALMA time estimates for unresolved top-hat CO(2--1) lines ($W=300$ km s$^{-1}$, $\delta v=50$ km s$^{-1}$, $z=1.2$), based on the 43-antenna Band 3 sensitivity at Dec $-27^\circ46^\prime$. $t_5$ is the on-source time per galaxy at integrated S/N=5, $T$ is the total on-source time for 30 galaxies and $T_{\rm exec}=1.5T$ illustrates an overhead allowance of 50\% of on-source time. The three-bin row sums ten targets in each of the $\dMS=0.1,0.3,1$ bins. All estimates assume unresolved emission.}}\label{tab:budget}
\begin{tabular}{lrrrrrr}\toprule
& \multicolumn{3}{c}{\rev{$C=0$}} & \multicolumn{3}{c}{\rev{$C=-0.44$}}\\\cmidrule(lr){2-4}\cmidrule(lr){5-7}
Offset & $t_5$ & \rev{$T$} & \rev{$T_{\rm exec}$} & $t_5$ & \rev{$T$} & \rev{$T_{\rm exec}$}\\
 & (h) & (h) & (h) & (h) & (h) & (h)\\\midrule
$\dMS=0.3$ & 3.48 & 104 & \rev{157} & 1.21 & 36 & \rev{54}\\
$\dMS=0.1$ & 31.3 & 940 & \rev{1410} & 4.13 & 124 & \rev{186}\\
Three bins (10 each) & --- & 351 & \rev{527} & --- & 56.5 & \rev{85}\\\bottomrule
\end{tabular}
\end{table}

\subsection{Connecting sample selection to spectral coverage}
\begin{figure}[H]\centering
\includegraphics[width=.99\linewidth]{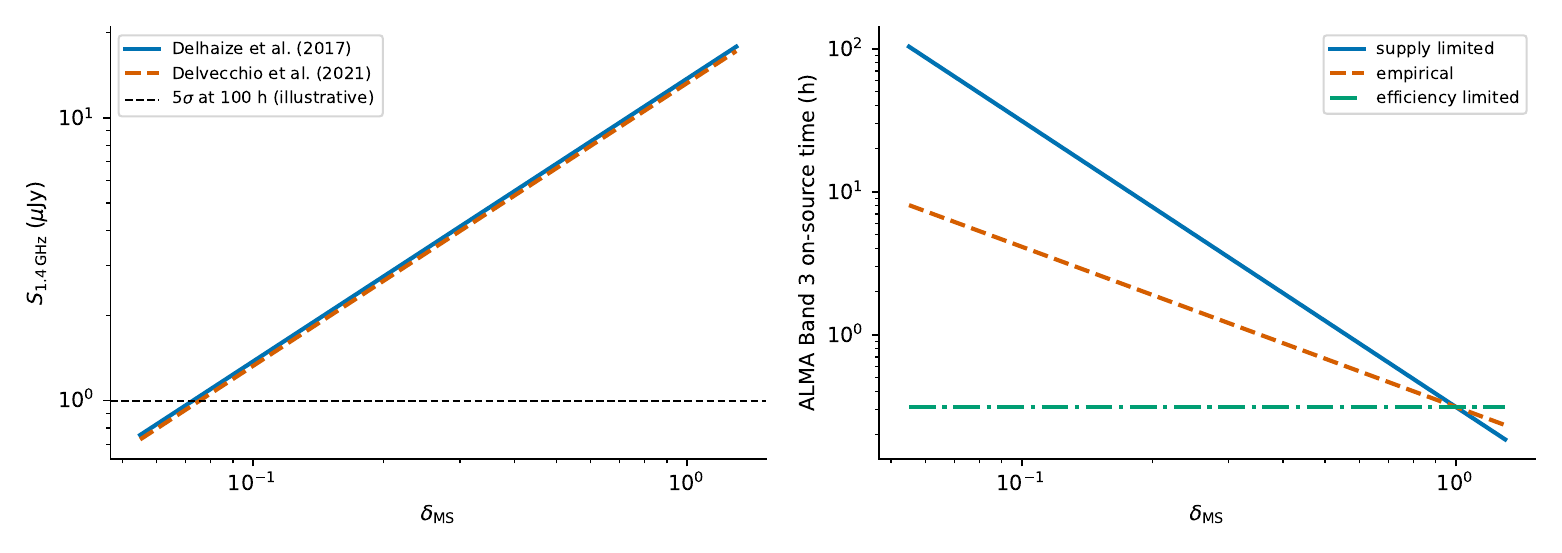}
\caption{Radio selection and molecular-gas observing costs for the same reference galaxy. Left: observed 1.4-GHz flux using the infrared--radio calibrations of Delhaize et al.~\citep{Delhaize2017} and Delvecchio et al.~\citep{Delvecchio2021}; dashed line is the $5\sigma$ threshold after 100 h if rms scales from an \emph{assumed} $2\,\mu$Jy at 1 h. Right: ideal ALMA on-source time for an integrated CO(2--1) $5\sigma$ line using the current-ALMA ASC $0.229768$ mJy per 50-km s$^{-1}$ at 1 h (Dec $-27^\circ46^\prime$).}\label{fig:selection}
\end{figure}

Figure~\ref{fig:selection} connects the illustrative radio and line limits to the same assumed population. Sources near $\dMS=0.1$ challenge both the completeness of flux-selected radio samples and the depth of gas-poor CO observations. \rev{Both calculations use the reference population and sensitivity assumptions specified in Section~\ref{sec:forecast}.} A sensible strategy is therefore to use a stellar-mass-selected optical/infrared parent catalogue and treat radio measurements as ancillary data, with deep or stacked continuum constraints for objects without individual detections. \rev{The faintest plausible gas-mass relation provides a conservative estimate of ALMA observing requirements.}

\rev{For this experiment, the WSU offers two important advantages: wider spectral coverage and more efficient access to additional diagnostics.} Larger simultaneous spectral coverage can reduce tuning losses for objects with photometric-redshift uncertainty \rev{and facilitate additional diagnostics within the accessible receiver and intermediate-frequency (IF) windows.} Better dust continuum constraints or CO excitation information may shrink the $\alpha_{\rm CO}/r_{21}$ ambiguity, while broader samples can improve random statistics. Their greatest leverage will come when the expanded observations are paired with information on metallicity, AGN contamination and radio--SFR calibration. \rev{Forward modelling can quantify how these improvements affect the recovered gas--SFR relation.}

\begin{figure}[H]\centering
\includegraphics[width=.74\linewidth]{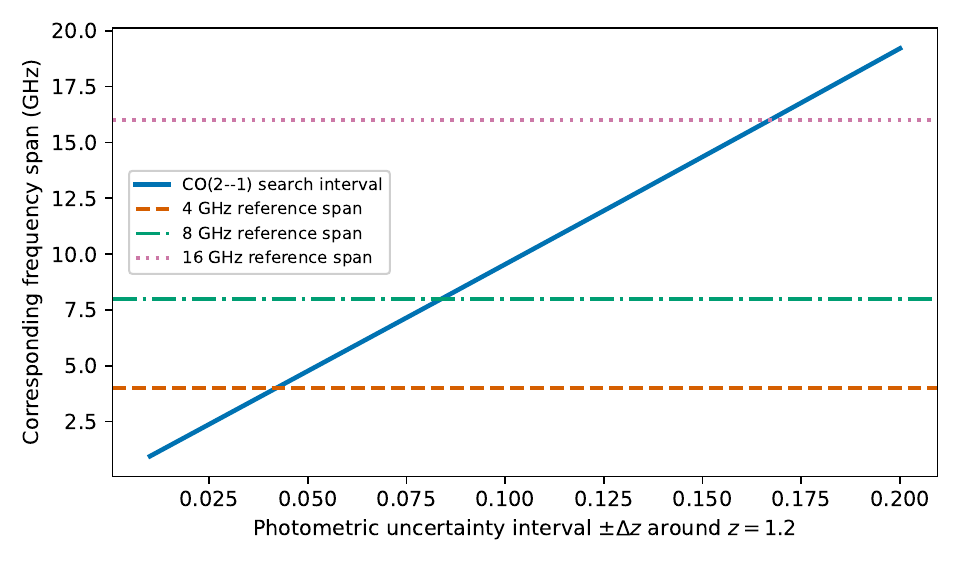}
\caption{Frequency span that must be searched for CO(2--1) around $z=1.2$ with a symmetric redshift interval. \rev{The horizontal lines mark 4, 8 and 16 GHz, the nominal per-sideband processed bandwidths used as reference scales for the present, initial and longer-term WSU stages. Usable contiguous coverage depends on the receiver and correlator setup.}}\label{fig:span}
\end{figure}

\rev{A frequency search provides a direct illustration of the gain from additional bandwidth.} A source at $z_0$ with uncertainty $\pm\Delta z$ requires CO(2--1) coverage over $\Delta\nu=\nu_{\rm rest}[(1+z_0-\Delta z)^{-1}-(1+z_0+\Delta z)^{-1}]$. Figure~\ref{fig:span} shows that for $z_0=1.2$ and $\Delta z=0.1$ the span is about 9.55 GHz. The WSU's wider usable spectral grasp may help in such a case, particularly at fixed spectral resolution; \rev{the effective contiguous coverage and number of tunings depend on the sideband placement, atmospheric transmission and correlator mode} \citep{ALMAWSUstatus2026,ALMAWSUtech2025}.

\subsection{Quantifying the contribution of the WSU}\label{sec:wsuimpact}
The first WSU stage is most directly relevant through its Band 2 spectral grasp. Improvements in line-imaging speed provide a second, configuration-dependent opportunity (Table~\ref{tab:instrument_comparison}). To quantify the impact of enhanced line-imaging efficiency, we adopt the benchmark factor-of-two speed gain, keeping the assumed CO line profile and point-source response fixed \citep{ALMAWSUoverview2026}. Since observing time at a given sensitivity scales inversely with imaging speed, the $C=0$ example at $\dMS=0.3$ decreases from 3.48 to 1.74 h per source. For a sample of 30 such galaxies, the total on-source time decreases from approximately 104 to 52 h. At $\dMS=0.1$, the analogous change is from 31.3 to 15.7 h per source (940 to 470 h for a 30-galaxy sample). \rev{These reductions apply if the line-imaging speed at 104.79 GHz doubles. The initial 36-antenna WSU stage has a published point-source sensitivity goal comparable to that of the current array.}

The second improvement is particularly valuable for dusty galaxies whose redshifts are photometric or uncertain. A CO(2--1) search around $z_0=1.2$ spanning $\pm0.1$ in redshift requires $\simeq9.55$ GHz of frequency coverage. The planned expansion from 4 to 8 GHz per sideband and polarization in the first WSU stage makes substantially larger sections of such an interval accessible in one tuning. While the exact number of tunings depends on sideband configuration and correlator modes, \rev{this expanded bandwidth can reduce the cost of targeting redshift-uncertain sources and help build a more representative sample, including galaxies without optical spectroscopy.} The improved spectral grasp can also ease complementary line searches where the relevant transitions lie within accessible receiver bands. Constraining CO excitation, by contrast, requires additional transitions observed at other frequencies: at $z=1.2$, CO(3--2) falls near $157.2$ GHz (ALMA Band 4), while CO(1--0) lies near $52.4$ GHz, outside the present ALMA receiver bands. \rev{Constraining $r_{21}$ thus requires complementary frequency coverage, while dust and metallicity measurements help calibrate gas masses.}

\begin{figure}[H]\centering
\includegraphics[width=.99\linewidth]{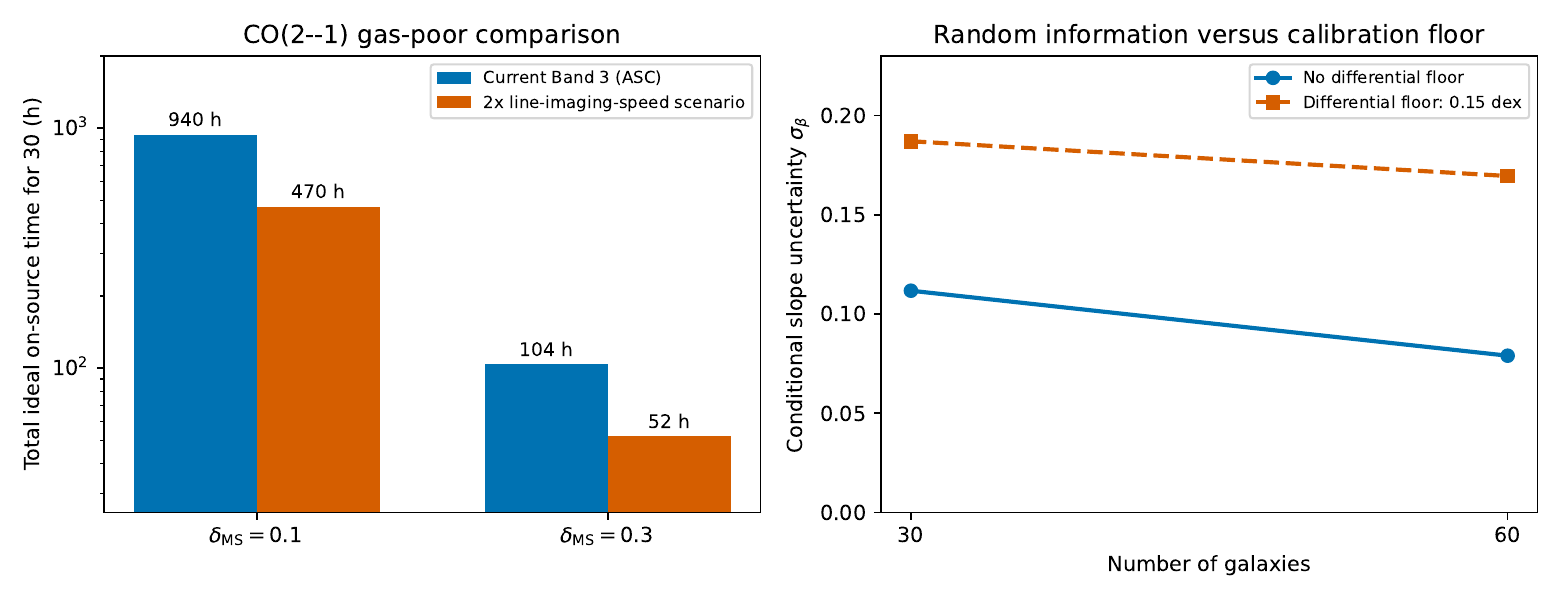}
\caption{Conditional scientific gain from the WSU reference speed improvement \citep{ALMAWSUoverview2026}. Left: ideal time to measure 30 unresolved CO(2--1) lines for the gas-poor $C=0$ model under current Band 3 sensitivity and a twofold line-imaging-speed scenario. Right: \rev{a lower bound on the slope uncertainty obtained by neglecting flux measurement errors} for $N=30$ and 60, with and without a \rev{0.15 dex per dex differential calibration floor}; the more conservative $5\sigma$-CO comparison is in Figure~\ref{fig:significance}. \rev{The time comparison assumes a design-level speed gain at the line frequency.}}\label{fig:wsuimpact}
\end{figure}

Figure~\ref{fig:wsuimpact} makes the two-way gain explicit: shorter line observations create room for a larger sample, while the information improvement is ultimately moderated by differential gas-mass calibration uncertainty. In the idealised $5\sigma$ three-bin comparison of Section~\ref{sec:results}, increasing the total sample from 30 to 60 changes the slope uncertainty from $0.191$ to $0.172$ when \rev{a differential calibration term of 0.15 dex per dex} remains. \rev{An upgraded programme can use the additional observing time both to expand the CO census and to calibrate excitation and gas masses in a representative subset.}

\section{Selection effects and comparison with public surveys}\label{sec:completeness}
\subsection{What can be learned from dust-selected samples}
\rev{Optically selected catalogues can omit a substantial fraction of the underlying dusty star-forming population.} The Great Observatories Origins Deep Survey ALMA programme (GOODS--ALMA 2.0) reports 13 optically faint or dark ($H$/$K$-dropout) objects among 88 \emph{millimetre-selected detections}, i.e. $13/88\simeq0.148$ of \emph{that detected sample} \citep{GomezGuijarroCat2022}. \rev{This fraction is conditional on millimetre detection. Xiao et al.~\citep{Xiao2023} also show that certain rest-UV and dropout selections miss dusty $z>3$ populations. The magnitude of these effects at $z=1.2$ requires a population-specific measurement.} Conversely, CO-blind ASPECS detects gas-rich sources without first requiring optical selection, and corrects its CO candidate statistics using injected-line completeness and false-positive fidelity \citep{Decarli2016,Decarli2020,Boogaard2019}. These studies motivate both an \emph{independent dust/radio-selected audit} and \rev{an empirically determined selection function}.

\subsection{A simple selection model}
Consider a bin in stellar mass, SFR and redshift that contains an intrinsic fraction $f_d$ of optically faint dusty galaxies. Let $p_b$ and $p_d$ be the respective probabilities that a bright and a dusty object enter the \emph{parent sample}. Then the parent-sample completeness and its dusty composition are exactly
\begin{equation}
 \mathcal C_{\rm parent}=(1-f_d)p_b+f_dp_d,\quad
 f_{d\mid\mathrm{sel}}=\frac{f_dp_d}{\mathcal C_{\rm parent}}.
 \label{eq:parentselection}
\end{equation}

If the dusty component has a true conditional mean $\log_{10}M_{\rm mol}$ shifted by $\Delta_d$ dex from the bright component, and each class is selected without further within-class gas dependence, the selection-induced shift of the \emph{mean logarithmic mass} relative to the complete mixture is
\begin{equation}
 b_{\rm sel}=\big(f_{d\mid\mathrm{sel}}-f_d\big)\Delta_d.
 \label{eq:selectionbias}
\end{equation}

Equations~(\ref{eq:parentselection}) and (\ref{eq:selectionbias}) quantify the change in sample composition and mean log-gas mass produced by unequal selection probabilities. With \emph{illustrative} $p_b=0.90$, $p_d=0.20$ and $\Delta_d=+0.30$ dex, an intrinsic dusty fraction $f_d=0.20$ yields $\mathcal C_{\rm parent}=0.76$ and $b_{\rm sel}\simeq-0.044$ dex. For $f_d=0.40$, the corresponding values are $0.62$ and $-0.081$ dex. \rev{Varying these illustrative fractions, selection probabilities and gas offsets reveals how a dependence of $f_d$ on $\dMS$ can bias both the normalisation and the slope sought in Section~\ref{sec:forward}.}

To test the specific contribution of radio imaging, we also compare an optical/NIR-prior sample with a counterpart-recovery case in the three SFR bins. For illustration we assume intrinsic optically faint fractions $(0.25,0.40,0.55)$, increasing with SFR offset, selection probabilities $(p_b,p_d)=(0.90,0.20)$, and a $+0.30$-dex gas-mass offset for the faint population. \rev{The adopted trend is qualitatively motivated by the dusty phases described by Cai et al.~\citep{Cai2013}, with illustrative fractions for the $z=1.2$ sample.} Missing sources are recovered with a probability set by the radio detection model below, provided that follow-up can supply reliable redshifts and stellar masses. At $\dMS=1$, parent-sample inclusion rises from about 52\% for optical/NIR priors alone to almost 100\% for illustrative 20-h radio pointings; at $\dMS=0.1$, it rises from about 73\% to 80\% (20 h) or 91\% (100 h). The selection-induced shift in the gas--SFR slope is $-0.046$, $+0.036$ and $+0.014$ dex per dex for optical priors, radio-assisted recovery at 20 h and at 100 h, respectively. \rev{Radio recovery can change the sign of the residual selection bias. The gain from SKAO depends on which sources are recovered and how accurately their selection probabilities are measured.}

\begin{figure}[H]\centering
\includegraphics[width=.97\linewidth]{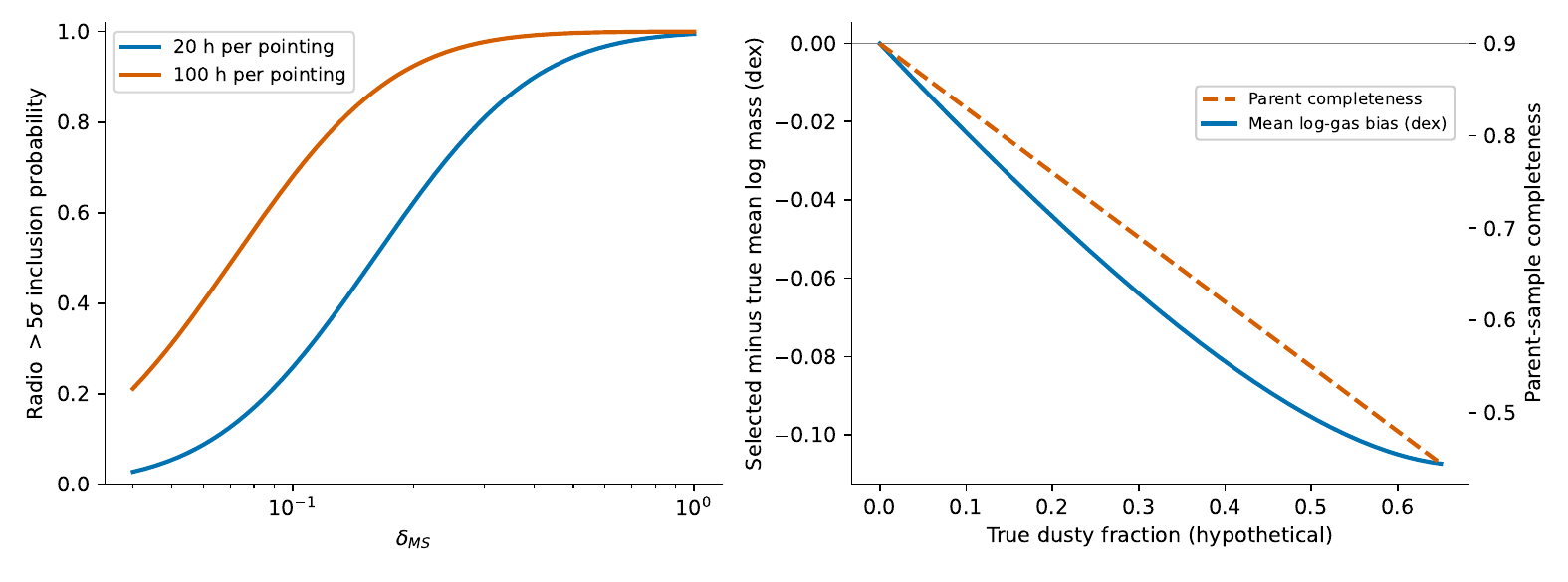}
\caption{\rev{Two selection-function tests using illustrative parameters} at $z=1.2$. Left: fraction of radio detections exceeding the nominal $5\sigma$ limit after a lognormal 0.30-dex intrinsic flux scatter and Gaussian measurement noise, for two integration times under the assumed $2\,\mu$Jy one-hour rms. Right: mean log-molecular-mass bias for a hypothetical optically faint subpopulation with a $+0.30$-dex conditional gas-mass shift, parent selection probabilities $p_b=0.90$ and $p_d=0.20$, and variable true dusty fraction. \rev{The assumed dusty fractions are independent of the GOODS--ALMA count.}}\label{fig:completeness}
\end{figure}

Radio selection introduces another bias because the infrared--radio relation has intrinsic scatter and can be affected by AGN emission. A $5\sigma$ detection cut selects the brighter tail of the radio flux distribution. Figure~\ref{fig:completeness} evaluates an explicitly conditional lognormal 0.30-dex flux scatter and Gaussian measurement noise for 20-hour and 100-hour radio pointings, given the adopted $2\,\mu$Jy (1-hour) continuum reference. \rev{The scatter and measurement noise produce a smooth dependence of selection probability on SFR offset.}

These calculations determine what must be \emph{measured} in any real application. A volume-defined, near-infrared (NIR) stellar-mass sample can be cross-checked against ALMA dust continuum and deep radio detections without optical counterparts, while retaining probability distributions for non-detections and uncertain matches. The selection matrix should depend at least on $(M_\star,z,\mathrm{SFR},A_V,\theta_{\rm src},\mathrm{AGN})$, where $A_V$ is visual-band dust attenuation and $\theta_{\rm src}$ denotes the angular size of the emitting galaxy; source-association completeness also needs independent tests. \rev{ASPECS provides a complementary CO-selected benchmark; the wider survey needs its own completeness measurements.} A practical inference must jointly model $p(\mathrm{parent\ selection})$, $p(\mathrm{SKAO\ detection})$, $p(\mathrm{ALMA\ targeting})$ and CO line recovery, including survey area and surface-brightness selection.

\subsection{CO-selected sources in ASPECS}
To ground our selection framework in observational data, we examine the publicly available ASPECS-LP Band 3 CO catalog \citep{Aravena2019,GonzalezLopez2019,Boogaard2020,ASPECSpublic}. Its sixteen high-fidelity entries report spectroscopic redshifts, spectral-energy-distribution (SED)-derived stellar masses and SFRs, CO integrated fluxes and errors, line widths, transitions and 1.2-mm continuum measurements. In this \emph{line-selected} sample, ten sources are CO(2--1) emitters at $1.037\leq z\leq1.551$ with observed integrated CO(2--1) fluxes $0.08$--$0.89$ Jy km s$^{-1}$ (median $0.41$ Jy km s$^{-1}$). \rev{These measurements establish the observed flux scale in the relevant band and redshift range. Survey completeness depends on line flux and width; the objects also span different stellar masses and therefore provide a population-level comparison with the single-mass example.}

Using the published ASPECS SED values and applying the \emph{same empirical Speagle normalisation} as in Eq.~(\ref{eq:ms}) separately at each measured redshift, only 2 of the 10 CO(2--1) detections have $\dMS<0.3$ and none has $\dMS<0.1$. \rev{This count describes the archival CO-selected sample under its identification criteria and adopted SFR and mass estimates. Measuring the recovery probability for gas-poor objects at fixed $M_\star$ and SFR requires an independently selected parent catalogue, including CO non-detections.} The evolutionary histories illustrated by Cai et al.~\citep{Cai2013} likewise show why a galaxy's position relative to a population relation does not uniquely determine its past.

An independently measured complementary number comes from GOODS--ALMA 2.0, a $72.42\,\mathrm{arcmin}^2$ 1.1-mm survey with 88 sources found through both a high-significance catalogue ($44$ objects at peak S/N $\geq5$) and a prior-assisted supplementary catalogue ($44$ at $3.5\leq\mathrm{S/N}<5$). Of the combined 88 sources, 13 were classified as optically faint or dark under the authors' heterogeneous $H$/$K$-dropout definitions \citep{GomezGuijarroCat2022,Xiao2023}. \rev{The conditional observed fraction is $13/88\simeq14.8\%$, with an exact two-sided binomial 95\% interval of 8.1--23.9\% (calculated here);} \rev{classification, field variance and prior-assisted source selection introduce additional uncertainties.} The millimetre sample has a published median redshift near $2.46$ \citep{Xiao2023}. \rev{The observed fraction therefore characterises the millimetre-selected sample; its relation to a mass-selected $z=1.2$ population depends on both selection and redshift.} Xiao et al.~\citep{Xiao2023} also discuss how a revised optical-photometry definition changes the membership of this nominally ``dark'' subset, showing why selection definitions matter.

\begin{figure}[H]\centering
\includegraphics[width=.78\linewidth]{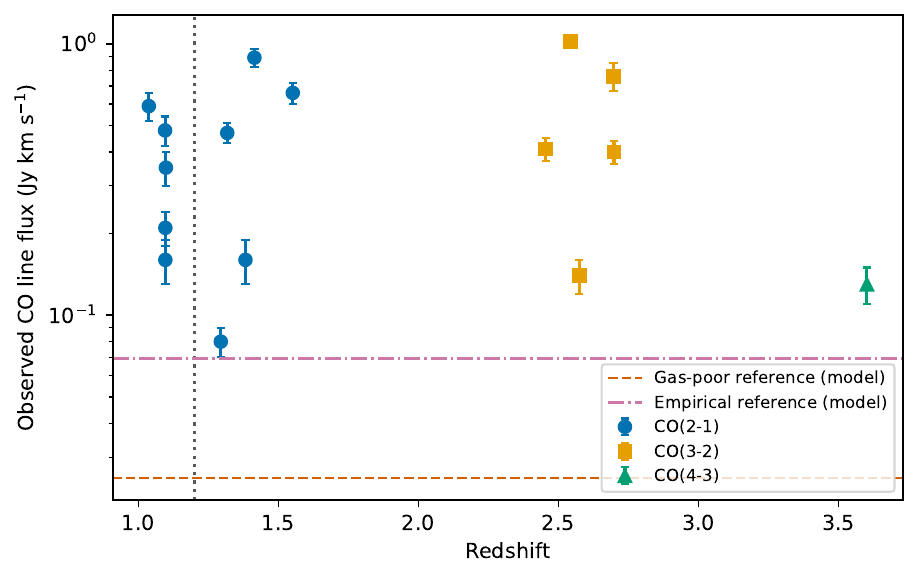}
\caption{\rev{Published ASPECS-LP Band 3 CO line fluxes and uncertainties, distinguished by transition. The horizontal lines at $0.025$ and $0.069$ Jy km s$^{-1}$ indicate the two fainter CO(2--1) predictions for the reference galaxy at $z=1.2$ and $\dMS=0.1$. The dotted vertical line marks the reference redshift.}}\label{fig:empirical}
\end{figure}

\rev{These samples provide empirical benchmarks for fluxes and obscuration. A mass-complete population analysis at $z=1.2$ requires its own selection function; we therefore vary the input fractions in the analytic selection test independently of the GOODS--ALMA statistic.} The corresponding empirical test calls for an area-defined mass-selected sample and injection--recovery completeness measurements in representative ALMA data.

\section{Precision of a population-level gas test}\label{sec:forward}
\subsection{A selection-aware end-to-end experiment}\label{sec:endtoend}
To assess whether the separation between gas models survives survey selection and incomplete CO measurements, we construct a forward model of the observed fluxes. \rev{We consider an illustrative deep-field experiment at $z\simeq1.2$.} A parent population with $-1\leq x=\log_{10}\dMS\leq0$ is assigned a dust-obscured fraction rising from 0.25 to 0.50 across this interval. Illustrative optical/NIR inclusion probabilities are 0.90 and 0.20 for the less- and more-obscured populations; radio-assisted recovery additionally requires a $5\sigma$ continuum detection and a successful multi-wavelength association (assumed probabilities 0.90 and 0.65). We adopt a radio map rms of $0.50\,\mu$Jy at 1.4 GHz, a total 0.30-dex radio--SFR scatter (including an illustrative 0.25 dispersion in radio spectral index), and an 8\% radio-AGN component with an assumed 0.70-dex excess. \rev{The radio depth is an assumed map sensitivity; VLA-COSMOS 3-GHz imaging provides an observational reference for deep radio surveys} \citep{Smolcic2017}. Photometric SFR offsets have Gaussian errors of 0.14 and 0.30 dex in the two populations, with an additional $-0.18$-dex mean shift for the obscured class.

Thirty targets are allocated evenly across three \emph{observed} offset bins, with 8, 3 and 1 h of current-ALMA-equivalent on-source time per object, from low to high SFR ($120$ h in total). \rev{The 120-h on-source budget corresponds to an illustrative 180-h execution budget with the overhead allowance in Table~\ref{tab:budget}; this is a demanding large-program-scale experiment. The deeper calculations in Section~\ref{sec:results} illustrate the cost of obtaining individual high-significance CO measurements throughout the sample.} For each target we draw an intrinsic CO scatter of 0.25 dex, an object-to-object $\alpha_{\rm CO}$ scatter of 0.18 dex and an excitation scatter of 0.06 dex. \rev{We also draw shared calibration terms: a normalisation offset with a standard deviation of 0.08 dex, a slope-calibration term $g$ with standard deviation $\sigma_g=0.15$ dex per dex, and a dusty-population CO offset with mean 0.15 dex and standard deviation 0.10 dex.} \rev{We add Gaussian noise to the simulated CO flux using the ALMA Sensitivity Calculator reference and retain all measured fluxes in the likelihood, including negative values and non-detections.}

For the three hypotheses $\beta=1+C=1,0.56,0$, we integrate the probability of each measured flux over the latent SFR, individual lognormal gas/conversion scatter and the population-level nuisance parameters. The SFR posterior uses the photometric measurement and, for the joint strategy, the full radio flux likelihood, including the AGN mixture. The parent distribution and the known optical/radio inclusion rules define the selection-conditioned comparison (Appendix~\ref{app:noise}). \rev{We generated 250 independent catalogues for each assumed gas--SFR relation,} analysing the optical/NIR and radio-assisted strategies with the same ALMA time allocation and equal model priors. The selection-conditioned likelihood assumes that dusty-class labels and an SFR estimate are available after successful counterpart confirmation.

\begin{figure}[H]\centering
\includegraphics[width=.99\linewidth]{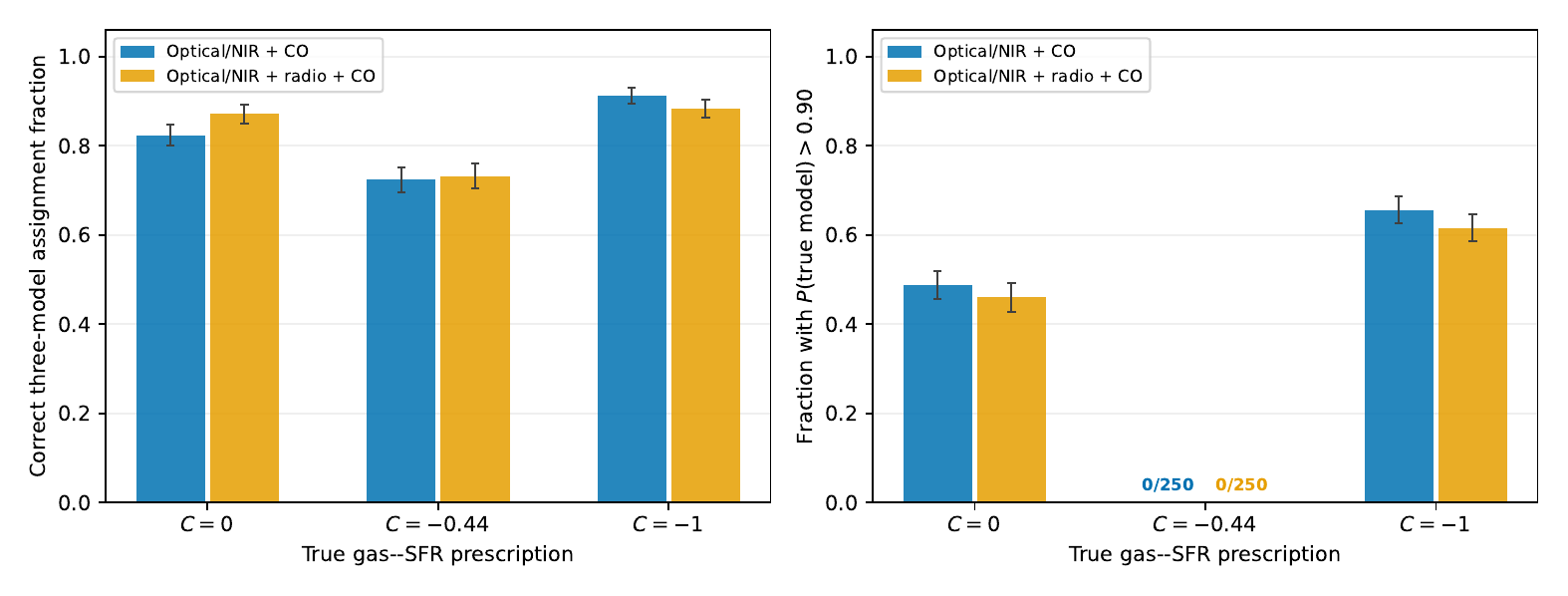}
\caption{End-to-end forward test for \rev{three input gas--SFR slopes}, with 30 targets in three observed offset bins and $120$ h of current-ALMA-equivalent on-source time. Left: \rev{fraction of 250 realisations correctly assigned to the model used to generate them} using full CO flux likelihoods; right: fraction for which the true model obtains posterior probability greater than 0.90. Colours distinguish optical/NIR selection alone from radio-assisted recovery and SFR constraints. Error bars represent binomial Monte Carlo standard errors; at $C=-0.44$ the two zero-height bars in the right panel are marked $0/250$. \rev{Dust fractions, radio depth and conversion-factor distributions follow the illustrative survey model described in the text.}}\label{fig:endtoend}
\end{figure}

Under these assumptions, the radio-assisted inclusion fraction rises from $\simeq0.64$ to $\simeq0.83$ in the parent population. The fraction of experiments \rev{assigning the largest posterior probability to the model used to generate the catalogue} is 0.82 versus 0.87 for $C=0$, 0.72 versus 0.73 for $C=-0.44$, and 0.91 versus 0.88 for $C=-1$ (optical-only versus radio-assisted, respectively). Binomial Monte Carlo errors are approximately $0.02$--$0.03$. For the gas-poor prescription, the median number of $\geq5\sigma$ CO measurements is only 15--16 out of 30; the remaining measured fluxes still contribute to the inference. In fact, the intermediate $C=-0.44$ prescription receives posterior probability above 0.90 in none of the 250 trials for either selection method (Figure~\ref{fig:endtoend}). The gain from SKAO is thus clearest in access to the underlying population; its effect on model identification depends on radio depth, obscuration and conversion-factor calibration. \rev{Increasing the shared slope-calibration uncertainty $\sigma_g$ from 0.15 to 0.30 dex per dex reduces joint-strategy correct-assignment rates to 0.47--0.73 in a separate 120-realisation stress test.} Increasing the assumed radio rms to $1.0\,\mu$Jy lowers parent inclusion from 0.83 to about 0.77. \rev{Both strategies use the same ALMA budget, with radio observations treated as ancillary survey data. The assignment rates are conditional on the adopted selection and calibration model.}

\subsection{Conversion factors and SFR errors}
The gas-mass conversion in Eq.~(\ref{eq:mol}) contains the ratio $\alpha_{\rm CO}/r_{21}$. A factor-of-two change in $\alpha_{\rm CO}$ changes an inferred mass by approximately $0.30$ dex, whereas a common shift affecting every galaxy would change the fitted intercept without changing its slope. Differential variation with metallicity, SFR or environment can mimic the slope contrast in Section~\ref{sec:results}, making multi-line and dust calibration a necessary part of the test. Similarly, in Eq.~(\ref{eq:radio}) a change $\Delta\alpha=0.3$ in the assumed radio spectral index changes the predicted observed 1.4-GHz flux at $z=1.2$ by $0.3\log_{10}(2.2)\simeq0.10$ dex; \rev{this uncertainty affects radio selection and inferred SFRs.}

Errors in the SFR coordinate also attenuate naive regressions. Writing $x_{\rm obs}=x+\eta$, with independent variance $\sigma_x^2$ and intrinsic variance $V_x$, the ordinary least-squares slope is multiplied on average by $V_x/(V_x+\sigma_x^2)$. Our forward experiment in Section~\ref{sec:endtoend} integrates over uncertain true SFRs, whereas the analytic classification in Section~\ref{sec:results} assumes exact bin positions and $5\sigma$ CO measurements; the latter remains a useful upper-bound calculation. The forward test still adopts known selection probabilities and simplified conversion-factor distributions, which must be measured for an observational sample.

\subsection{What the observations could establish}
The goal is to measure the gas--SFR relation at fixed stellar mass and redshift well enough to distinguish populations with different molecular-gas content, after accounting for the conversion factors and the probability that each source entered the sample. Such a measurement would still leave the cause of the difference open. Gas depletion through starvation, gas expulsion and suppression of star-formation efficiency may overlap in the measured parameter space. Stellar ages, environment, \HI\ observations where possible, and gas kinematics would be needed to narrow the physical interpretation.

\section{Related applications to feedback and reionization}\label{sec:othercases}
The same complementary tracers offer opportunities for two other open problems, even though they demand different statistical and spatial scales from the gas-regulation case study.

\subsection{Jet-driven feedback}
Radio continuum can map jets, lobes and aged plasma, while ALMA traces the molecular material exposed to their energy deposition. \rev{A broad CO wing traces disturbed molecular gas; assessing whether that gas escapes requires kinematic and gravitational constraints.} For a Gaussian residual CO component with line-of-sight velocity dispersion $\sigma_b$, the fraction of emission at projected speeds $|v|>v_{\rm esc}$ is $\mathrm{erfc}[v_{\rm esc}/(\sqrt{2}\sigma_b)]$, where $v_{\rm esc}$ is the assumed local escape speed and $\mathrm{erfc}$ denotes the complementary error function. For $v_{\rm esc}=500$ km s$^{-1}$, this fraction is approximately 4.6\% for $\sigma_b=250$ km s$^{-1}$ and 27\% for $\sigma_b=450$ km s$^{-1}$. These fractions are kinematic descriptors, not escaping mass fractions. Resolved rotation models, an estimate of the gravitational potential, spatially resolved gas maps and measurements of radio-jet power are needed to interpret them \citep{Hardcastle2020,Harrison2024,Fluetsch2019,Cicone2014}. In practice, radio morphology is most useful when it helps establish the geometry and timescale of a disturbance rather than simply identifying an AGN counterpart.

\subsection{The reionization era}
SKA-Low will target the statistical 21-cm signal of the intergalactic medium. ALMA spectroscopy of luminous [C\,{\sc ii}] or [O\,{\sc iii}] emitters can improve the physical characterisation and redshifts of selected galaxies; \rev{wide-area galaxy catalogues provide the density tracer for cross-power measurements} \citep{Lidz2009,Mesinger2024,Moriwaki2019,MoriwakiBeane2024,GagnonHartman2025,LeFevre2020}. For Gaussian galaxy-redshift errors of standard deviation $\sigma_z$, the cross-power along line-of-sight modes of comoving wavenumber $k_\parallel$ is attenuated by $\exp[-k_\parallel^2(c\sigma_z/H(z))^2/2]$, where $c$ is the speed of light and $H(z)$ the Hubble parameter. At $z=7$, $k_\parallel=0.1$ Mpc$^{-1}$ and $\sigma_z=0.1$, the ideal attenuation factor is approximately $2.2\times10^{-3}$; for $\sigma_z=0.001$, it approaches unity. The strong attenuation at photometric-redshift precision illustrates the information gained from ALMA spectroscopy of suitable cross-survey tracers. Foreground exclusion, shot noise, source bias and overlapping survey volumes remain essential to any end-to-end significance forecast. As in the gas case, the relevant question is whether the additional information changes an inferred physical parameter, not only whether more sources are detected.

\section{Observational priorities}\label{sec:roadmap}
Executing this framework requires a well-defined parent sample with quantifiable selection functions. This is more demanding than identifying radio sources with plausible optical counterparts. A near-infrared mass-selected catalogue with SFR probability distributions and documented photometric depth should be supplemented by deep radio imaging, including its non-detections and an explicit AGN component. \rev{The radio data provide independent constraints on obscured star formation and nuclear activity.}

ALMA follow-up should cover a deliberately broad range in SFR at fixed mass and redshift. Preserving a measured integrated-flux estimate for each pre-selected target, even when negative, avoids creating a second selection on CO significance. Representative multi-line and dust measurements are needed to quantify $r_{21}$ and $\alpha_{\rm CO}$ as functions of galaxy properties; those nuisance distributions should be fitted jointly rather than fixed by a CO-selected comparison sample.  Realistic injection and recovery in cubes or visibilities would complete the transition from the conditional limits here to a demonstrable survey design.

\section{Conclusions}\label{sec:conclusions}
The combination of SKAO radio surveys and ALMA molecular-line measurements provides a route to the long-standing question of whether reduced star formation primarily reflects a lack of gas or a change in the efficiency of star formation. Our $z=1.2$ case study makes this distinction quantitative. At fixed stellar mass, three representative gas--SFR behaviours give CO(2--1) fluxes of $0.025$, $0.069$ and $0.251$ Jy km s$^{-1}$ at an SFR one tenth of the empirical comparison value. These differences are large enough to motivate a targeted population experiment, but its sensitivity depends on the full gas and SFR distribution rather than the brightest CO detections alone.

Using the present ALMA Band 3 sensitivity, the faintest reference line requires about 31 h for an ideal unresolved $5\sigma$ measurement. A conditional twofold line-imaging-speed gain would bring this to approximately 16 h; the initial WSU Band 2 deployment instead has a published point-source sensitivity goal comparable to the present array, with twice the system bandwidth. For 30 galaxies all at $\dMS=0.3$, the corresponding ideal budget falls from 104 to 52 h; a three-bin sample of ten galaxies per bin instead needs about 351 h with the present Band 3 reference. This change is scientifically consequential: samples spanning contrasting levels of star formation become more affordable, and the time released can be used to calibrate CO excitation and related gas-mass tracers. The planned doubling of instantaneous correlated bandwidth in the initial WSU stage offers a complementary benefit. For the $\pm0.1$ photometric-redshift interval examined here, the CO(2--1) search spans approximately 9.55 GHz; wider usable spectral coverage helps extend the analysis to objects lacking secure optical redshifts, an important route to mitigating selection against dusty galaxies.

The available surveys already demonstrate why such a strategy matters. ASPECS supplies observed CO fluxes across the relevant redshift range, while GOODS--ALMA identifies optically faint or dark objects within a millimetre-selected population. \rev{Together they illustrate the importance of accounting for selection when interpreting gas regulation.} SKAO can help recover obscured sources missing from an optical-prior list and constrain radio-based SFR and AGN contributions; ALMA WSU will facilitate molecular-line searches and follow-up of the resulting, better-characterised population. Our explicit selection comparison also shows that radio depth and counterpart recovery determine whether this addition reduces a bias. The particularly valuable advance is the ability to compare \emph{distributions} of gas mass at fixed stellar mass and SFR rather than infer evolution from a subset chosen by CO brightness or optical accessibility.

\rev{The forward test quantifies model discrimination using the full set of CO flux measurements.} At a fixed $120$-h ideal ALMA budget, 30 targets yield correct three-way model assignments in roughly 72--91\% of synthetic catalogues with optical/NIR selection alone. \rev{Radio-assisted recovery increases parent inclusion from about 64\% to 83\%; the effect on assignment rates depends on the underlying gas--SFR relation.} For the intermediate $C=-0.44$ prescription, none of the 250 trials in either selection strategy reaches posterior probability 0.90 for \rev{the true input model, even though it has the largest posterior probability in most trials.} \rev{A more representative population, accurate radio-based SFR constraints and multi-transition, opacity, dust and metallicity diagnostics address distinct sources of uncertainty.} The same principle extends to jet-driven feedback and reionization, where the relevant information comes from combining measurements of physically different components.

The interpretation of this comparison is compatible with different galaxy evolutionary histories, including those in which individual systems depart strongly from the observed star-forming sequence. \rev{The dusty proto-spheroid histories of Cai et al.~\citep{Cai2013} illustrate how individual evolutionary tracks can depart from the ensemble SFR--mass relation.} The joint SKAO--ALMA WSU approach can test contrasting gas behaviours within well-defined populations while providing the ancillary evidence needed to connect those behaviours to physical evolution. Ultimately, combining broader population sampling, targeted molecular-line spectroscopy, and systematic calibration will provide tighter observational constraints on galaxy quenching mechanisms.

\dataavailability{Publicly available datasets were analyzed in this study. The data can be found in the references cited in the article.}

\acknowledgments{M.B. acknowledges support from INAF under the ``A systematic search for ultra-bright high-z strongly lensed galaxies in Planck catalogues'' mini-grant and the ``Bayesian AI-driven Real-time Inference for Statistically Tractable Astronomy (BARISTA)'' Curiosity Techno grant. \rev{We thank both anonymous reviewers for their constructive comments and suggestions.}}

\funding{This research received no external funding.}

\conflictsofinterest{The authors declare no conflict of interest.}

\appendix
\setcounter{section}{0}% Begin appendices with Appendix A in MDPI class
\section{Noise, line shape and survey selection}\label{app:noise}
For a line sampled in channels indexed by $i$, let $m_i=A\,p_i$, where $A$ is the amplitude to be fitted and $p_i$ is a known line-profile template. We denote the covariance matrix of the spectral noise by $\mathbf K$ (distinct from the amplitude $A$). The matched-filter amplitude variance is
\begin{equation}
\operatorname{Var}(\hat A)=(\boldsymbol{p}^{\mathsf T}\mathbf K^{-1}\boldsymbol{p})^{-1},
\end{equation}
provided the template and covariance are known. For a flat profile spanning $W/\delta v$ independent channels, this reduces to the integrated-flux approximation in Eq.~(\ref{eq:lim}). For line scans with unknown centre, shape and width, the significance threshold must account for correlated trials; spatially resolved and filtered signals need a more complete model. Gaussian double-horned profiles and broad wings have different effective significance at fixed integrated flux. This motivates observation-specific injection recovery rather than a universal line-mass threshold.

For the forward experiment we work with measured \emph{integrated} CO fluxes $\hat F_i$ and noise $s_i$, and draw the latent log flux $u_i=\log_{10}F_i$ from a normal distribution with mean
\begin{equation}
 \mu_i=\log_{10}F_{\rm MS}+(\beta+g)x_i+a+\Delta_{d}d_i,
\end{equation}
where $x_i$ is the true SFR offset, $d_i\in\{0,1\}$ indicates the dusty class, $a$ is the shared conversion normalisation, \rev{$g$ is a shared slope-calibration term with standard deviation $\sigma_g$} and $\Delta_d$ is the population-specific gas offset. Its scatter is the quadrature sum of intrinsic gas, object-to-object $\alpha_{\rm CO}$ and excitation scatter. The CO factor is evaluated in \emph{linear} flux, including $\hat F_i<0$:
\begin{equation}
 p(\hat F_i\mid\mu_i,s_i)=\int_{-\infty}^{\infty}\!\mathcal N(\hat F_i;10^u,s_i^2)\,\mathcal N(u;\mu_i,\sigma_u^2)\,\mathrm du.
\end{equation}
We marginalise over $x_i$ using its photometric likelihood and, when available, its radio-flux likelihood with lognormal radio scatter and an AGN mixture. \rev{The common terms $(a,g,\Delta_d)$ are integrated jointly at sample level.} We evaluate the flux convolution on an adaptive log-flux interval using Gauss--Legendre quadrature and interpolate its smooth dependence on $\mu_i$; tests at higher quadrature orders give stable posterior odds. Since inclusion depends on the observed photometric/radio quantities and dusty class but not directly on the CO flux or hypothesis $\beta$, conditioning on those covariates makes the selection normalisation common to the competing slope models. This simplification would fail if CO or unmodelled gas properties affected the parent selection.

If selection depends on measured radio flux $S_{\rm rad}$, line flux $F_{\rm CO}$ and photometric quantities $\boldsymbol q$, the correct population likelihood includes the selection function $\mathcal S(S_{\rm rad},F_{\rm CO},\boldsymbol q)$, with latent SFR and mass parameters marginalised over their probability distributions. The three-bin classification calculation likewise assumes known population bins and uniformly measured CO lines; a flux-space likelihood with survey selection is required to obtain a detection probability for a specified programme.


\begin{thebibliography}{99}\small
\bibitem{Smolcic2017} Smol\v{c}i\'c, V. et al. (2017). The VLA-COSMOS 3 GHz Large Project: Continuum data and source catalog release. \emph{A\&A} \textbf{602}, A1. \url{https://doi.org/10.1051/0004-6361/201628704}.
\bibitem{Ricci2023} Ricci, C.; Chang, C.-S.; Kawamuro, T.; et al. (2023). A Tight Correlation between Millimeter and X-Ray Emission in Accreting Massive Black Holes from $<100$ mas Resolution ALMA Observations. \emph{ApJL} \textbf{952}, L28. \url{https://doi.org/10.3847/2041-8213/acda27}.
\bibitem{Bonato2024Galaxies} Bonato, M.; Baronchelli, I.; Casasola, V.; De Zotti, G.; Trobbiani, L.; Ruli, E.; et al. (2024). Correlations between IR Luminosity, Star Formation Rate, and CO Luminosity in the Local Universe. \emph{Galaxies} \textbf{12}, 37. \url{https://doi.org/10.3390/galaxies12040037}.
\bibitem{Bonato2021AandA} Bonato, M.; Prandoni, I.; De Zotti, G.; et al. (2021). The LOFAR Two-metre Sky Survey Deep Fields: A new analysis of low-frequency radio luminosity as a star-formation tracer in the Lockman Hole region. \emph{A\&A} \textbf{656}, A48. \url{https://doi.org/10.1051/0004-6361/202141286}.
\bibitem{Bonato2021MNRAS} Bonato, M.; Prandoni, I.; De Zotti, G.; Brienza, M.; Morganti, R.; Vaccari, M. (2021). New constraints on the 1.4 GHz source number counts and luminosity functions in the Lockman Hole field. \emph{MNRAS} \textbf{500}, 22--33. \url{https://doi.org/10.1093/mnras/staa3218}.
\bibitem{Bonato2025ApJ} Bonato, M.; Baronchelli, I.; De Zotti, G.; et al. (2025). ALMACAL. XV. Band 3 ALMA Survey and Number Counts. \emph{ApJ} \textbf{995}, 170. \url{https://doi.org/10.3847/1538-4357/ae1958}.
\bibitem{Cai2013} Cai, Z.-Y.; Lapi, A.; Xia, J.-Q.; De Zotti, G.; Negrello, M.; et al. (2013). A Hybrid Model for the Evolution of Galaxies and Active Galactic Nuclei in the Infrared. \emph{ApJ} \textbf{768}, 21. \url{https://doi.org/10.1088/0004-637X/768/1/21}.
\bibitem{Leslie2020} Leslie, S. K. et al. (2020). The VLA-COSMOS 3 GHz Large Project: Evolution of Specific Star Formation Rates out to $z\sim5$. \emph{ApJ} \textbf{899}, 58. \url{https://doi.org/10.3847/1538-4357/aba044}.
\bibitem{GomezGuijarro2022} G\'omez-Guijarro, C. et al. (2022). GOODS--ALMA 2.0: Starbursts in the main sequence reveal compact star formation regulating galaxy evolution prequenching. \emph{A\&A} \textbf{659}, A196. \url{https://doi.org/10.1051/0004-6361/202142352}.
\bibitem{Xiao2023} Xiao, M.-Y. et al. (2023). The hidden side of cosmic star formation at $z>3$: Bridging optically dark and Lyman-break galaxies with GOODS--ALMA. \emph{A\&A} \textbf{672}, A18. \url{https://doi.org/10.1051/0004-6361/202245100}.
\bibitem{MoriwakiBeane2024} Moriwaki, K.; Beane, A.; Lidz, A. (2024). Insights into the 21 cm field from the vanishing cross-power spectrum at the epoch of reionization. \emph{MNRAS} \textbf{530}, 3183--3194. \url{https://doi.org/10.1093/mnras/stae1050}.
\bibitem{ALMAWSUstatus2026} ALMA Observatory (2026). \emph{WSU Program: staged deployment and 2026 programme update}. \url{https://www.almaobservatory.org/en/scientists/alma-2030-wsu/wsu-program/}.
\bibitem{ALMAWSUtech2025} ALMA Observatory. \emph{WSU Technology}. \url{https://www.almaobservatory.org/en/scientists/alma-2030-wsu/wsu-technology/}.
\bibitem{SKAOspec2026} SKA Observatory. \emph{SKA Telescope Specifications}. \url{https://www.skao.int/en/science-users/SKA%20Telescope%20Specifications%20Overview}.
\bibitem{Bolatto2013} Bolatto, A. D.; Wolfire, M.; Leroy, A. K. (2013). The CO-to-H$_2$ Conversion Factor. \emph{ARA\&A} \textbf{51}, 207. \url{https://doi.org/10.1146/annurev-astro-082812-140944}.
\bibitem{Braun2019} Braun, R.; Bonaldi, A.; Bourke, T.; Keane, E.; Wagg, J. (2019). Anticipated Performance of SKA Phase 1. \emph{arXiv:1912.12699}. \url{https://arxiv.org/abs/1912.12699}.
\bibitem{Carilli2013} Carilli, C. L.; Walter, F. (2013). Cool Gas in High-Redshift Galaxies. \emph{ARA\&A} \textbf{51}, 105. \url{https://doi.org/10.1146/annurev-astro-082812-140953}.
\bibitem{Carpenter2022} Carpenter, J.; Brogan, C.; Iono, D.; Mroczkowski, T. (2022). The ALMA2030 Wideband Sensitivity Upgrade. \emph{ALMA Memo 621, arXiv:2211.00195}. \url{https://arxiv.org/abs/2211.00195}.
\bibitem{Chowdhury2020} Chowdhury, A.; Kanekar, N.; Chengalur, J. N.; Sethi, S.; Dwarakanath, K. S. (2020). H\,\textsc{i} 21-centimetre emission from an ensemble of galaxies at an average redshift of one. \emph{Nature} \textbf{586}, 369. \url{https://doi.org/10.1038/s41586-020-2794-7}.
\bibitem{Cicone2014} Cicone, C. et al. (2014). Massive molecular outflows and evidence for AGN feedback from CO observations. \emph{A\&A} \textbf{562}, A21. \url{https://doi.org/10.1051/0004-6361/201322464}.
\bibitem{Catinella2018} Catinella, B. et al. (2018). xGASS: total cold gas scaling relations and molecular-to-atomic gas ratios. \emph{MNRAS} \textbf{476}, 875. \url{https://doi.org/10.1093/mnras/sty089}.
\bibitem{Chowdhury2021} Chowdhury, A.; Kanekar, N.; Das, B.; Dwarakanath, K. S.; Sethi, S. (2021). GMRT Detection of HI 21-cm Emission from Star-forming Galaxies at $z\simeq1.3$. \emph{arXiv:2105.06773}. \url{https://arxiv.org/abs/2105.06773}.
\bibitem{Cortese2021} Cortese, L.; Catinella, B.; Smith, R. (2021). The Dawes Review 9: The role of cold gas stripping on the star formation quenching of satellite galaxies. \emph{PASA} \textbf{38}, e035. \url{https://doi.org/10.1017/pasa.2021.18}.
\bibitem{Decarli2020} Decarli, R. et al. (2020). The ALMA Spectroscopic Survey in the Hubble Ultra Deep Field: Multiband Constraints on Line-luminosity Functions and the Cosmic Density of Molecular Gas. \emph{ApJ} \textbf{902}, 110. \url{https://doi.org/10.3847/1538-4357/abaa3b}.
\bibitem{Delhaize2017} Delhaize, J. et al. (2017). The VLA-COSMOS 3 GHz Large Project: The infrared-radio correlation of star-forming galaxies and AGN to $z\lesssim6$. \emph{A\&A} \textbf{602}, A4. \url{https://doi.org/10.1051/0004-6361/201629430}.
\bibitem{Delvecchio2021} Delvecchio, I. et al. (2021). The infrared--radio correlation of star-forming galaxies is strongly stellar-mass dependent. \emph{A\&A} \textbf{647}, A123. \url{https://doi.org/10.1051/0004-6361/202039647}.
\bibitem{GagnonHartman2025} Gagnon-Hartman, S.; Davies, J. E.; Mesinger, A. (2025). Detecting galaxy--21-cm cross-correlation during reionization. \emph{A\&A} \textbf{699}, A131. \url{https://doi.org/10.1051/0004-6361/202554456}.
\bibitem{Fluetsch2019} Fluetsch, A. et al. (2019). Cold molecular outflows in the local Universe and their feedback effect on galaxies. \emph{MNRAS} \textbf{483}, 4586. \url{https://doi.org/10.1093/mnras/sty3449}.
\bibitem{Hardcastle2020} Hardcastle, M. J.; Croston, J. H. (2020). Radio galaxies and feedback from AGN jets. \emph{New Astronomy Reviews} \textbf{88}, 101539. \url{https://doi.org/10.1016/j.newar.2020.101539}.
\bibitem{Harrison2024} Harrison, C. M.; Ramos Almeida, C. (2024). Observational Tests of AGN Feedback: An Overview of Approaches and Interpretation. \emph{Galaxies} \textbf{12}, 17. \url{https://doi.org/10.3390/galaxies12020017}.
\bibitem{Hodge2020} Hodge, J. A.; da Cunha, E. (2020). High-redshift star formation in the Atacama large millimetre/submillimetre array era. \emph{Royal Society Open Science} \textbf{7}, 200556. \url{https://doi.org/10.1098/rsos.200556}.
\bibitem{Jarvis2025} Jarvis, M. J. et al. (2025). MIGHTEE-HI: The direct detection of neutral hydrogen in galaxies at $z>0.25$. \emph{MNRAS} \textbf{544}, 193. \url{https://doi.org/10.1093/mnras/staf1702}.
\bibitem{Kennicutt2012} Kennicutt, R. C.; Evans, N. J. (2012). Star Formation in the Milky Way and Nearby Galaxies. \emph{ARA\&A} \textbf{50}, 531. \url{https://doi.org/10.1146/annurev-astro-081811-125610}.
\bibitem{Krumholz2009} Krumholz, M. R.; McKee, C. F.; Tumlinson, J. (2009). The atomic-to-molecular transition in galaxies II: H\,\textsc{i} and H$_2$ column densities. \emph{ApJ} \textbf{693}, 216. \url{https://doi.org/10.1088/0004-637X/693/1/216}.
\bibitem{LeFevre2020} Le F\`evre, O. et al. (2020). The ALPINE-ALMA [CII] survey: Strategy, observations and sample properties. \emph{A\&A} \textbf{643}, A1. \url{https://doi.org/10.1051/0004-6361/201936965}.
\bibitem{Lidz2009} Lidz, A. et al. (2009). Probing Reionization with the 21 cm Galaxy Cross-Power Spectrum. \emph{ApJ} \textbf{690}, 252. \url{https://doi.org/10.1088/0004-637X/690/1/252}.
\bibitem{Mesinger2024} Mesinger, A. et al. (2024). ESO--SKAO Synergies for the Epoch of Reionisation and Cosmic Dawn. \emph{The Messenger} \textbf{193}, 24. \url{https://doi.org/10.18727/0722-6691/5365}.
\bibitem{Moriwaki2019} Moriwaki, K.; Yoshida, N.; Eide, M. B.; Ciardi, B. (2019). Cross-correlation between the 21-cm signal and [O\,\textsc{iii}] emitters during early cosmic reionization. \emph{MNRAS} \textbf{489}, 2471. \url{https://doi.org/10.1093/mnras/stz2308}.
\bibitem{MorgantiOosterloo2018} Morganti, R.; Oosterloo, T. (2018). The interstellar and circumnuclear medium of active nuclei traced by HI 21-cm absorption. \emph{A\&ARv} \textbf{26}, 4. \url{https://doi.org/10.1007/s00159-018-0109-x}.
\bibitem{Planck2018_cosmology} Planck Collaboration, Aghanim, N., Akrami, Y., et al. (2020). Planck 2018 results. VI. Cosmological parameters. \emph{A\&A}, \textbf{641}, A6. \url{https://doi.org/10.1051/0004-6361/201833910}.
\bibitem{Prandoni2024} Prandoni, I. et al. (2024). An ESO--SKAO Synergistic Approach to Galaxy Formation and Evolution Studies. \emph{The Messenger} \textbf{193}, 14. \url{https://doi.org/10.18727/0722-6691/5363}.
\bibitem{Saintonge2017} Saintonge, A. et al. (2017). xCOLD GASS: The Complete IRAM 30 m Legacy Survey of Molecular Gas for Galaxy Evolution Studies. \emph{ApJS} \textbf{233}, 22. \url{https://doi.org/10.3847/1538-4365/aa97e0}.
\bibitem{SaintongeCatinella2022} Saintonge, A.; Catinella, B. (2022). The Cold Interstellar Medium of Galaxies in the Local Universe. \emph{ARA\&A} \textbf{60}, 319. \url{https://doi.org/10.1146/annurev-astro-021022-043545}.
\bibitem{SchinnererLeroy2024} Schinnerer, E.; Leroy, A. K. (2024). Molecular gas and the star-formation process on cloud scales in nearby galaxies. \emph{ARA\&A} \textbf{62}, 369. \url{https://doi.org/10.1146/annurev-astro-071221-052651}.
\bibitem{Solomon2005} Solomon, P. M.; Vanden Bout, P. A. (2005). Molecular Gas at High Redshift. \emph{ARA\&A} \textbf{43}, 677. \url{https://doi.org/10.1146/annurev.astro.43.051804.102221}.
\bibitem[Speagle et al.(2014)]{Speagle2014} Speagle, J. S. et al. (2014). A Highly Consistent Framework for the Evolution of the Star-Forming Main Sequence from $z\sim0$--6. \emph{ApJS} \textbf{214}, 15. \url{https://doi.org/10.1088/0067-0049/214/2/15}.
\bibitem[Tacconi et al.(2018)]{Tacconi2018} Tacconi, L. J. et al. (2018). PHIBSS: Unified Scaling Relations of Gas Depletion Time and Molecular Gas Fractions. \emph{ApJ} \textbf{853}, 179. \url{https://doi.org/10.3847/1538-4357/aaa4b4}.
\bibitem{Tacconi2020} Tacconi, L. J.; Genzel, R.; Sternberg, A. (2020). The Evolution of the Star-Forming Interstellar Medium across Cosmic Time. \emph{ARA\&A} \textbf{58}, 157. \url{https://doi.org/10.1146/annurev-astro-082812-141034}.
\bibitem{ALMATechHandbook2026} ALMA Observatory (2026). \emph{ALMA Cycle 13 Technical Handbook}, Doc. 13.3, version 1.0, March 2026, Chapters 4 and 9. \url{https://almascience.eso.org/documents-and-tools/cycle13/alma-technical-handbook}.
\bibitem{ALMAProposersGuide2026} ALMA Observatory (2026). \emph{Cycle 13 Proposer's Guide}, Appendix A.5.2: Band-2/Band-3 selection. \url{https://almascience.eso.org/proposing/proposers-guide}.
\bibitem{GomezGuijarroCat2022} G\'omez-Guijarro, C. et al. (2022). GOODS--ALMA 2.0: Source catalog, number counts, and prevailing compact sizes in 1.1-mm galaxies. \emph{A\&A} \textbf{658}, A43. \url{https://doi.org/10.1051/0004-6361/202141615}.
\bibitem{Decarli2016} Decarli, R. et al. (2016). ALMA Spectroscopic Survey in the Hubble Ultra Deep Field: CO Luminosity Functions and the Evolution of the Cosmic Density of Molecular Gas. \emph{ApJ} \textbf{833}, 69. \url{https://doi.org/10.3847/1538-4357/833/1/69}.
\bibitem{Aravena2019} Aravena, M. et al. (2019). The ALMA Spectroscopic Survey in the Hubble Ultra Deep Field: Evolution of the molecular gas in CO-selected galaxies. \emph{ApJ} \textbf{882}, 136. \url{https://doi.org/10.3847/1538-4357/ab30df}.
\bibitem{GonzalezLopez2019} Gonz\'alez-L\'opez, J. et al. (2019). The ALMA Spectroscopic Survey in the HUDF: CO emission lines and 3 mm continuum sources. \emph{ApJ} \textbf{882}, 139. \url{https://doi.org/10.3847/1538-4357/ab3105}.
\bibitem{Boogaard2020} Boogaard, L. A. et al. (2020). The ALMA Spectroscopic Survey in the HUDF: CO Excitation and Atomic Carbon in Star-Forming Galaxies at $z=1$--3. \emph{ApJ} \textbf{902}, 109. \url{https://doi.org/10.3847/1538-4357/abb82f}.
\bibitem{ASPECSpublic} ASPECS Collaboration (2020). \emph{ASPECS Large Program: Band 3 CO-selected sample, machine-readable source table}, public release 2020-09-21. \url{https://aspecs.info/ASPECS-LP-TABLES/2019_band3_co_selected_sample.dat}; metadata \url{https://aspecs.info/ASPECS-LP-TABLES/2019_band3_co_selected_sample_readme.txt}.
\bibitem{Spilker2018} Spilker, J. S. et al. (2018). Molecular Gas Contents and Scaling Relations for Massive, Passive Galaxies at Intermediate Redshifts from the LEGA-C Survey. \emph{ApJ} \textbf{860}, 103. \url{https://doi.org/10.3847/1538-4357/aac438}.
\bibitem{Boogaard2019} Boogaard, L. A. et al. (2019). The ALMA Spectroscopic Survey in the HUDF: Nature and Physical Properties of Gas-mass Selected Galaxies Using MUSE Spectroscopy. \emph{ApJ} \textbf{882}, 140. \url{https://doi.org/10.3847/1538-4357/ab3102}.
\bibitem{ALMAWSUoverview2026} ALMA Observatory. ALMA2030 Wideband Sensitivity Upgrade: overview and science performance goals. Public programme documentation, accessed 20 October 2026. \url{https://www.almaobservatory.org/en/scientists/alma-2030-wsu/}.
\bibitem{SKAOcalc2026} SKA Observatory. SKA-Low and SKA-Mid public sensitivity calculators: supporting documentation. \url{https://www.skao.int/en/science-users/ska-tools/493/ska-sensitivity-calculators}.
\bibitem[Meyer et al.(2017)]{Meyer2017} \rev{Meyer, M.; Robotham, A.; Obreschkow, D.; Westmeier, T.; Duffy, A.R.; Staveley-Smith, L. (2017). Tracing H\,\textsc{i} Beyond the Local Universe. \emph{PASA} \textbf{34}, e052. \url{https://doi.org/10.1017/pasa.2017.31}.}
\bibitem{CidFernandes2005} \rev{Cid Fernandes, R.; Mateus, A.; Sodr\'e, L.; Stasi\'nska, G.; Gomes, J.M. (2005). Semi-empirical analysis of Sloan Digital Sky Survey galaxies -- I. Spectral synthesis method. \emph{MNRAS} \textbf{358}, 363--378. \url{https://doi.org/10.1111/j.1365-2966.2005.08752.x}.}
\bibitem{Murphy2011} \rev{Murphy, E.J. et al. (2011). Calibrating Extinction-free Star Formation Rate Diagnostics with 33 GHz Free-free Emission in NGC 6946. \emph{ApJ} \textbf{737}, 67. \url{https://doi.org/10.1088/0004-637X/737/2/67}.}
\bibitem{Humire2025} \rev{Humire, P.K. et al. (2025). Spatially resolved spectrophotometric SED modeling of NGC 253's central molecular zone. I. Star formation in extragalactic giant molecular clouds. \emph{A\&A} \textbf{699}, A183. \url{https://doi.org/10.1051/0004-6361/202553897}.}
\end{thebibliography}
\end{document}